\documentclass[pra,aps,twocolumn,10pt,floatfix,superscriptaddress]{revtex4-2}
\usepackage{amsmath}
\usepackage{amssymb}
\usepackage{graphicx}
\usepackage{color}
\usepackage{soul}
\usepackage[utf8]{inputenc}
\usepackage[T1]{fontenc}
\usepackage{array}
\usepackage{comment}
\usepackage{multirow,ulem}
\usepackage[caption=false]{subfig}
\usepackage{hyperref}
\hypersetup{
	colorlinks=true,
	linkcolor=blue,
	filecolor=magenta,     
	urlcolor=blue,
	pdftitle={Overleaf Example},
	pdfpagemode=FullScreen,
}
\begin{document}

\title{Intermittency in rainfall: insights from stochastic resetting}

\author{Joya GhoshDastider}
\affiliation{Department of Physics, Indian Institute of Technology, Guwahati 781039, Assam, India} 

\author{D. Pal}
\affiliation{Department of Physics, Indian Institute of Technology, Guwahati 781039, Assam, India} 

\author{Arnab Pal}
\email{arnabpal@imsc.res.in}
\affiliation{The Institute of Mathematical Sciences, CIT Campus, Taramani,
Chennai 600113, India} 
\affiliation{Homi Bhabha National Institute, Training School Complex, Anushakti Nagar, Mumbai, Maharashtra 400094, India}

\author{Pankaj Kumar Mishra}
\email{pankaj.mishra@iitg.ac.in}
\affiliation{Department of Physics, Indian Institute of Technology, Guwahati 781039, Assam, India}

\date{\today}

\begin{abstract}

Rainfall is inherently intermittent, with irregular wet and dry spells accompanied by large fluctuations in intensity. We develop a stochastic resetting framework with a random refractory period to capture this temporal structure. During wet spells, rainfall intensity evolves through geometric Brownian motion, while stochastic termination brings the wet phase to an end and initiates a dry interval of random duration. Rainfall then resumes at a prescribed intensity, setting up a recurrent sequence of stochastic wet and dry episodes. Using renewal theory, we derive the time dependent and stationary statistics of rainfall intensity and establish how the distributions of wet and dry spell durations shape its long time behaviour. We compare theoretical predictions with rainfall records from 700 stations in North-East India during $2001-2020$, obtained from the NASA database. The framework captures key features of the observed intensity distributions and the distinct statistical characteristics of wet and dry spells. Our results highlight how the interplay of multiplicative fluctuations, stochastic resetting, and refractory periods can provide a unified description of rainfall intermittency, with potential relevance to a broader class of naturally intermittent processes.
%}
\end{abstract}

\flushbottom

\maketitle
\section{Introduction}   \label{sec1}

Rainfall is a fundamental component of the Earth's hydrological cycle, with direct consequences for regional climate, water availability, agriculture, and ecosystem dynamics~\cite{hasan2010simple,arvind2017statistical,muthiah2024analyzing,duan2023application}. Although precipitation may appear continuous when averaged over sufficiently large spatial and temporal scales, its local dynamics are intrinsically intermittent~\cite{PhysRevLett.122.158702}. Rainfall typically occurs in bursts of varying intensity and duration, separated by intervals during which precipitation is absent or negligibly small. Such alternations between active and inactive periods are observed across a wide range of geographical regions and climatic conditions, reflecting the stochastic nature of atmospheric processes and the complex dynamics underlying the formation and evolution of precipitation systems~\cite{fall2021performance}. From a statistical physics perspective, rainfall therefore provides a natural example of an intermittent stochastic process in which both the fluctuations of the active dynamics and the temporal organization of successive events determine the observed statistics~\cite{tichavsky2019dry}.

A statistical characterization of rainfall requires more than describing the probability distribution of precipitation intensity; it must also account for the temporal correlations and duration statistics associated with wet and dry periods. In particular, the distributions of rainfall event durations and the waiting times between successive events provide important insights into the temporal organization and intermittent nature of precipitation~\cite{zelalem2023bayesian, ghoshdastider2025kolmogorov}. These distributions need not be characterized by a single timescale and can vary considerably with geographical location, seasonal conditions, and underlying atmospheric dynamics. An appropriate stochastic framework should therefore account for both the fluctuations in rainfall intensity and the statistical properties of the intervals separating successive rainfall events~\cite{northrop2024stochastic}.

Several stochastic approaches have been developed to describe the intermittent nature of rainfall. An important early contribution was made by Hasselmann in 1976, who introduced stochastic forcing into climate models to account for the effects of unresolved internal variability~\cite{hasselmann1976stochastic}. This framework was subsequently employed to explain sea-surface temperature anomalies~\cite{frankignoul1977stochastic,lemke1977stochastic}. Among numerous different approaches, Markov Chain models have been employed, wherein each day’s rainfall state (wet or dry) depends on the previous day’s state. Higher-order Markov models can further incorporate the influence of multiple preceding days~\cite{ng2018generation,hassan2014application}. Although such models can capture the temporal persistence of rainfall events, they primarily describe statistical transitions between wet and dry states rather than explicitly accounting for the underlying stochastic dynamics of rainfall intensity.

Another widely adopted approach involves parametric statistical models, in which rainfall amounts are described using prescribed probability distributions, such as Exponential, Gamma, Weibull, and Log-Normal distributions~\cite{ng2018generation,li2014assessing,gao2020development}. These models provide useful descriptions of rainfall statistics; however, their applicability often depends on the estimation and calibration of distribution parameters using region-specific observational data. Consequently, their predictive performance and transferability across different geographical and climatic conditions can be limited. Hybrid approaches have also been developed, incorporating Bayesian techniques to establish probabilistic relationships between rainfall intensity and wet-period duration~\cite{zelalem2023bayesian}. Furthermore, autoregressive integrated moving average (ARIMA) models have been employed to account for seasonal and non-seasonal variations in rainfall time series through appropriate autoregressive, differencing, and moving-average terms~\cite{qin2018estimating,wei2017potential,alam2024enhanced}. Despite their usefulness in statistical forecasting, these approaches do not always provide an adequate physical description of the stochastic evolution of rainfall intensity and its coupling to the occurrence and termination of wet and dry periods.

A natural framework for describing intermittent rainfall is provided by stochastic processes with alternating wet and dry phases. During wet periods, rainfall intensity evolves continuously according to a stochastic dynamical law, whereas the termination of a rainfall event is followed by a finite dry interval during which the intensity vanishes~\cite{PhysRevLett.106.160601}. Such dynamics can be understood within the framework of stochastic resetting, which describes the interruption of an evolving stochastic trajectory at random times and its subsequent restart from a prescribed initial condition. Over the past decade, stochastic resetting has emerged as a powerful framework for investigating non-equilibrium phenomena, with applications ranging from first-passage and target-search problems \cite{PhysRevLett.106.160601,evans2020stochastic,reuveni_optimal_2016,pal_first_2017,chechkin2018random,gupta2014fluctuating,kusmierz2014first,kumar2023universal,biswas2025target,de2020optimization,Bressloff2020TargetCompetition,Bressloff2025StochasticCalculus} to chemical kinetics \cite{reuveni2014role}, biophysical processes \cite{RevModPhys.83.81}, ecological systems \cite{baird2012dung,paramanick2024uncovering,mori2025optimal}, operations research \cite{roy2024queues,bonomo2021mitigating}, and finance \cite{jolakoski2023first,stojkoski2022income}; see Refs.~\cite{evans2020stochastic,gupta2022stochastic,pal2022inspection,pal2024random} for reviews. Resetting can significantly modify the dynamical properties of stochastic systems, leading to nontrivial stationary states and altered first-passage statistics \cite{PhysRevLett.106.160601,evans2020stochastic,pal2015diffusion,pal2024random}. For intermittent rainfall, the termination of a wet episode can be viewed as a resetting event, followed by a random refractory period during which the system remains inactive before restarting from a prescribed positive intensity. This provides a natural extension of conventional stochastic resetting to processes with finite waiting times between successive active episodes \cite{evans2019effects,maso2019stochastic}.

Motivated by the connection between stochastic resetting and intermittent dynamics, in this paper we develop a stochastic resetting model with a random refractory period to describe intermittent rainfall. During wet periods, the rainfall intensity evolves according to geometric Brownian motion (GBM), consistent with the approximately Log-Normal distribution of nonzero rainfall intensities. Each wet episode terminates through resetting to a predefined intensity, followed by a finite dry interval, after which the stochastic dynamics restarts from a prescribed positive intensity. We analyze half-hourly rainfall time series from North-East India ($26.05^\circ\mathrm{N}$–$26.95^\circ\mathrm{N}$, $88.05^\circ\mathrm{E}$–$94.95^\circ\mathrm{E}$) from May to October month over the period $2001-2020$~\cite{datasets} and find that both wet and dry durations are well described by stretched exponential distributions. Incorporating these empirically inferred waiting-time distributions into the model, we employ renewal theory \cite{evans2019effects,evans2020stochastic,PhysRevE.106.034126} to derive the stationary rainfall intensity distribution, comprising a continuous contribution from wet periods and a delta-function peak at the reset intensity associated with dry periods. We further investigate its moments and asymptotic behavior, identifying conditions for their convergence and demonstrating that a stationary distribution can exist even when its moments diverge. Finally, we show a comparison between theoretical predictions and empirical rainfall distributions across different stations and years which reveal how the statistics of wet and dry intervals strongly govern the stationary properties of intermittent rainfall.

Our manuscript is organized as follows. In Sec.~\ref{sec1}, we characterize rainfall intermittency using observational data and extract the statistical distributions of wet and dry patch durations. Here we also introduce the stochastic resetting model with a random refractory period, describing rainfall intensity through geometric Brownian motion. In Sec.~\ref{sec4}, we employ renewal theory to derive the time dependent and stationary probability distributions. Section~\ref{sec5} is devoted to the analysis of stationary moments, their convergence conditions, and the asymptotic behavior of the intensity distribution. In Sec.~\ref{sec6}, we compare the theoretical predictions with rainfall observations from different stations and years. Finally, we summarize our main findings in Sec.~\ref{sec:conclusion}. Detailed derivations and additional calculations are provided in the Appendix~\ref{app:probability_distribution}.

\section{Empirical Characterization of Rainfall Intermittency}
\label{sec1}

In this section, we investigate the intermittent nature of rainfall through an empirical characterization of wet and dry periods. We begin by identifying rainfall as a sequence of alternating wet and dry patches and examining the statistical distributions of their durations. These empirical observations provide insights into the temporal organization of rainfall and motivate the physical interpretation of its intermittent dynamics~\cite{ghoshdastider2026controllingrainfallstatistics}. Building on this characterization, we introduce a stochastic resetting framework incorporating a random refractory period to capture the essential statistical features of rainfall intermittency.

%%%%%%%%%%%%%%%%%%%%%%%%%%%%%%%%%%%%%%%%%%%%%%%%%%%%%%%%%%%%%%%

\subsection{Rainfall as alternating wet and dry patches}
\begin{figure}[h!]
    \centering
        \includegraphics[width=0.45\textwidth]{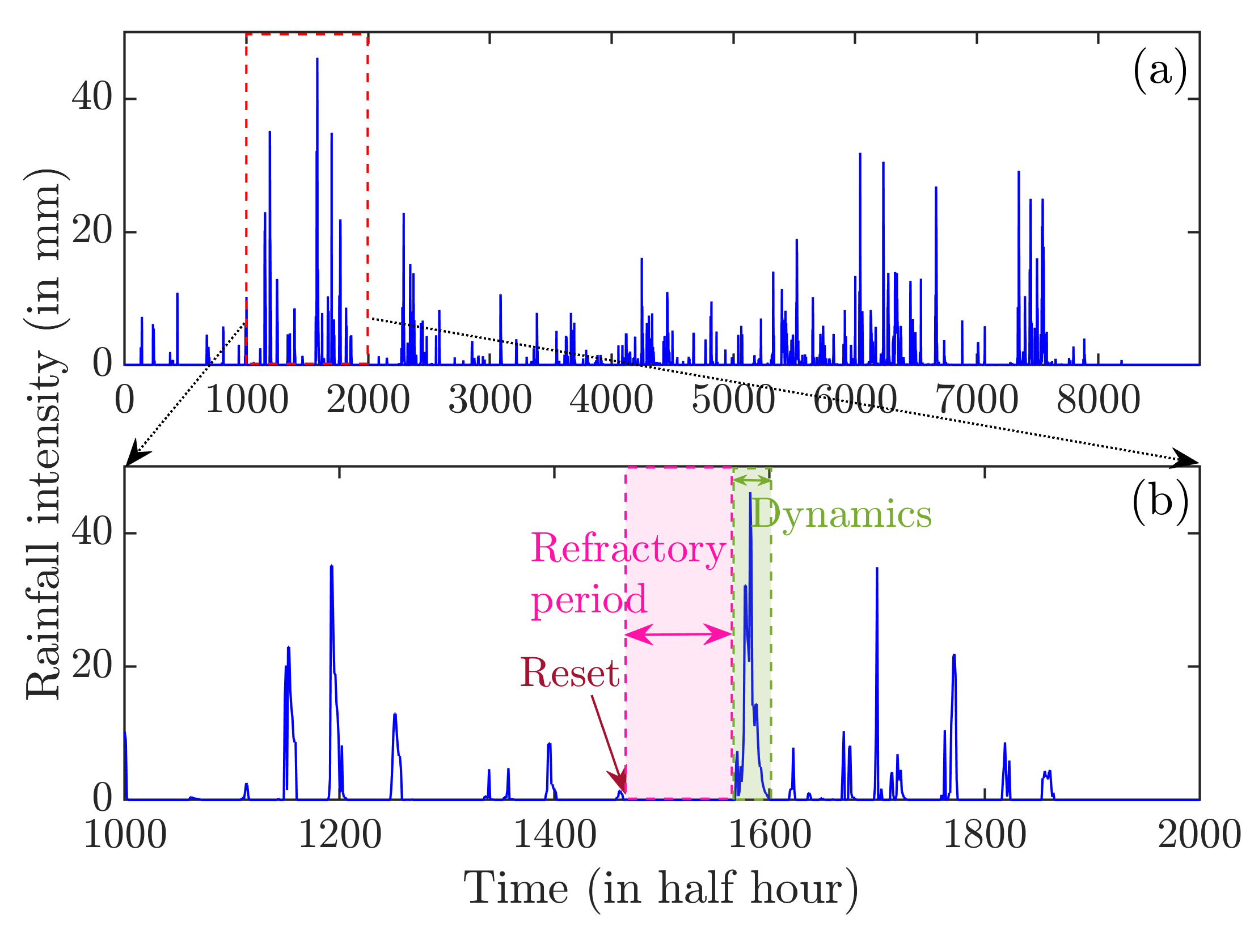}
\caption{Temporal evolution of rainfall intensity. (a) Observed rainfall time series recorded at a station located at $(26.05^\circ\mathrm{N},,88.05^\circ\mathrm{E})$ during 2001. (b) Enlarged view of the time series in (a), illustrating the wet period (active stochastic dynamics), the dry period (refractory interval), and the resetting event marking the termination of a rainfall event.}
    \label{fig1}
\end{figure}

The intermittent nature of rainfall is illustrated in Fig.~\ref{fig1}, where we present an observed rainfall time series recorded at the station located at $26.05^{\circ}\text{N}, 88.05^{\circ}\text{E}$ during the year $2001$. Fig.~\ref{fig1}(a) displays the temporal evolution of rainfall over the period May-October, revealing a sequence of precipitation events separated by intervals of zero rainfall. To characterize this temporal structure, we consider an enlarged portion of the time series in Fig.~\ref{fig1} (b). We identify two distinct intervals: a wet patch, corresponding to a continuous period of nonzero rainfall (shown in light green shaded area), and a dry patch, corresponding to the subsequent interval during which rainfall is absent (shown in light pink shaded area). We highlight the reset event (shown with brown arrow) as the termination of the wet patch and onset of a dry patch. The termination of a wet patch marks the end of an active rainfall event, whereas the duration of the following dry patch determines the waiting time before the next active event. Thus, the rainfall time series can be represented as a sequence of alternating wet and dry intervals.

%%%%%%%%%%%%%%%%%%%%%%%%%%%%%%%%%%%%%%%%%%%%%%%%%%%%%%%%%%%%%%
\subsection{Statistical distributions of wet and dry periods}
\label{subsec:waiting_time}
%%%%%%%%%%%%%%%%%%%%%%%%%%%%%%%%%%%%%%%%%%%%%%%%%%%%%%%%%%%%%%

To quantify the temporal organization of rainfall intermittency, we investigate the statistical distributions of the durations of wet and dry patches extracted from the observed rainfall time series. A wet patch duration i.e. a continuous interval of nonzero rainfall intensity is denoted by $t_w$, and a dry patch duration which corresponds to the subsequent interval during which rainfall is absent, is denoted by $t_d$. The probability distributions of these two quantities provide distinct information about the temporal characteristics of rainfall.

\begin{figure}[h!]
    \centering
        \includegraphics[width=0.45\textwidth]{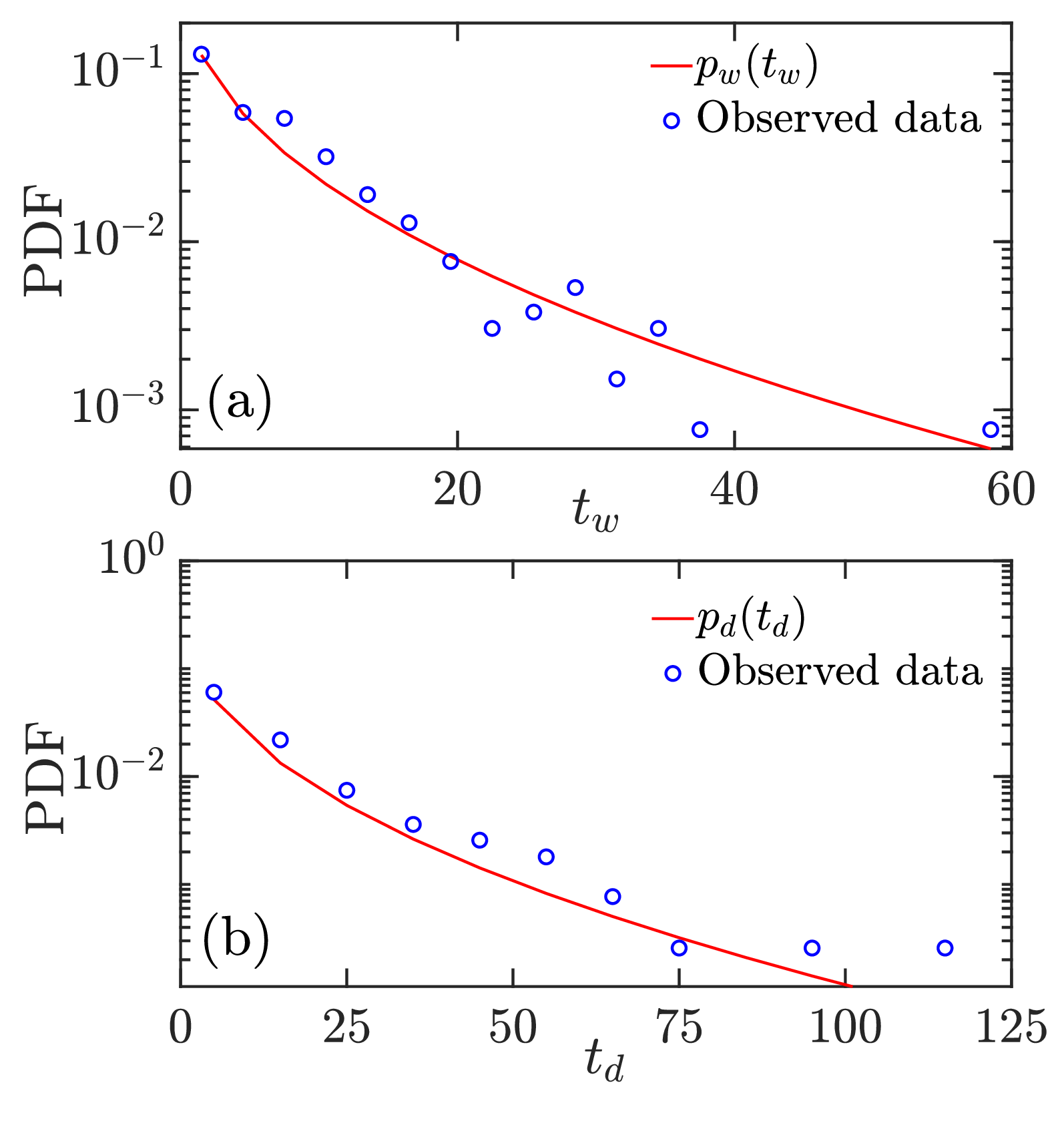}
     \caption{Distribution of Reset and refractory period obtained from observed rainfall data of one station ($26.05^{\circ}\text{N}, 88.05^{\circ}\text{E}$) of the year $2001$. (a) Distribution of observed wet patch duration $t_{w}$ (shown with blue circles) fitted with stretched exponential PDF (red curve). This one shows the distribution of resetting time. (b) Distribution of observed dry patch duration $t_{d}$ (shown with blue circles) fitted with stretched exponential PDF (red curve). This one shows the distribution of refractory period. } \label{fig2}
\end{figure}

Figure~\ref{fig2} shows the probability distributions of wet- and dry patch durations, $p_w(t_w)$ and $p_d(t_d)$, respectively, obtained from the half-hourly rainfall time series of a representative station located at $(26.05^\circ\mathrm{N},88.05^\circ\mathrm{E})$ during 2001. To distinguish between wet and dry periods, we introduce a rainfall threshold of $0.001$ mm: an observation below this threshold is classified as a dry half-hour, whereas an observation above it is classified as a wet half-hour. A wet (dry) patch is then defined as a sequence of at least three consecutive wet (dry) half-hour observations. Applying this criterion to the rainfall records from all $700$ stations over the $20$ year period ($2001–2020$), we find that both wet and dry patch duration distributions are well described by stretched exponential functions. In particular, the probability density of the wet patch duration is fitted by

\begin{equation}
p_w(t_{w})=
\frac{1}{\Gamma(1+\beta^{-1})}
\exp\left[-\left(t_{w}\right)^\beta\right],
\label{eq:wet_pdf}
\end{equation}
where $\beta$ is the corresponding stretched exponential exponent. Similarly, the probability density of the dry patch duration is described by

\begin{equation}
p_d(t_{d})=
\frac{1}{\Gamma(1+\alpha^{-1})}
\exp\left[-\left(t_{d}\right)^\alpha\right],
\label{eq:dry_pdf}
\end{equation}
where $\alpha$ is the exponent. 

From the analysis over all the observed rainfall records, we obtain an average value of $\beta\simeq 0.51$ for the wet patch distribution and $\alpha\simeq 0.40$ for the dry patch distribution. These values indicate that both distributions have stretched exponential forms with exponents smaller than unity. Consequently, the distributions decay more slowly than exponential distributions, reflecting a broad range of characteristic durations in both active and inactive rainfall intervals.

It is important to note that the wet and dry patch distributions exhibit different exponents, indicating that the temporal persistence of rainfall events and the waiting times between successive events are statistically distinct. Thus, a description based on a single characteristic timescale would not adequately represent the temporal organization observed of rainfall~\cite{ghoshdastider2025kolmogorov}.

The observed stretched exponential distributions provide the statistical basis for the stochastic model developed in the following sections. In particular, we will show that the wet patch distribution determines the random duration of the active stochastic dynamics, whereas, the dry period distribution will determine the duration of the subsequent inactive state.

%%%%%%%%%%%%%%%%%%%%%%%%%%%%%%%%%%%%%%%%%%%%%%%%%%%%%%%%%%%%%%
\subsection{Physical interpretation and motivation for stochastic resetting with a refractory period}
\label{subsec:physical_motivation}
%%%%%%%%%%%%%%%%%%%%%%%%%%%%%%%%%%%%%%%%%%%%%%%%%%%%%%%%%%%%%%

The above statistical analysis reveals that intermittent rainfall consists of two alternating processes with distinct temporal characteristics. During a wet patch, the rainfall intensity evolves continuously and fluctuates in time. At the end of the rainfall event, the intensity vanishes and the system enters an inactive state. The subsequent dry interval has a finite duration, after which another rainfall event may develop. Therefore, the temporal evolution of rainfall cannot be described solely by the stochastic fluctuations of its intensity; the termination of active events and the waiting times associated with inactive intervals must also be incorporated. Thus, this cycle, consisting of three successive stages gets repeated as following:

\begin{enumerate}
    \item \textit{Active dynamics:} The rainfall intensity evolves stochastically during a wet patch. 

    \item \textit{Resetting:} The active dynamics terminates after a randomly distributed wet patch duration and the rainfall intensity resets to a threshold value.

    \item \textit{Refractory period:} The system remains inactive for a randomly distributed dry patch duration, after which the rainfall resumes i.e., the active stochastic dynamics restarts.
\end{enumerate}

\begin{figure}[h!]
    \centering
        \includegraphics[width=0.45\textwidth]{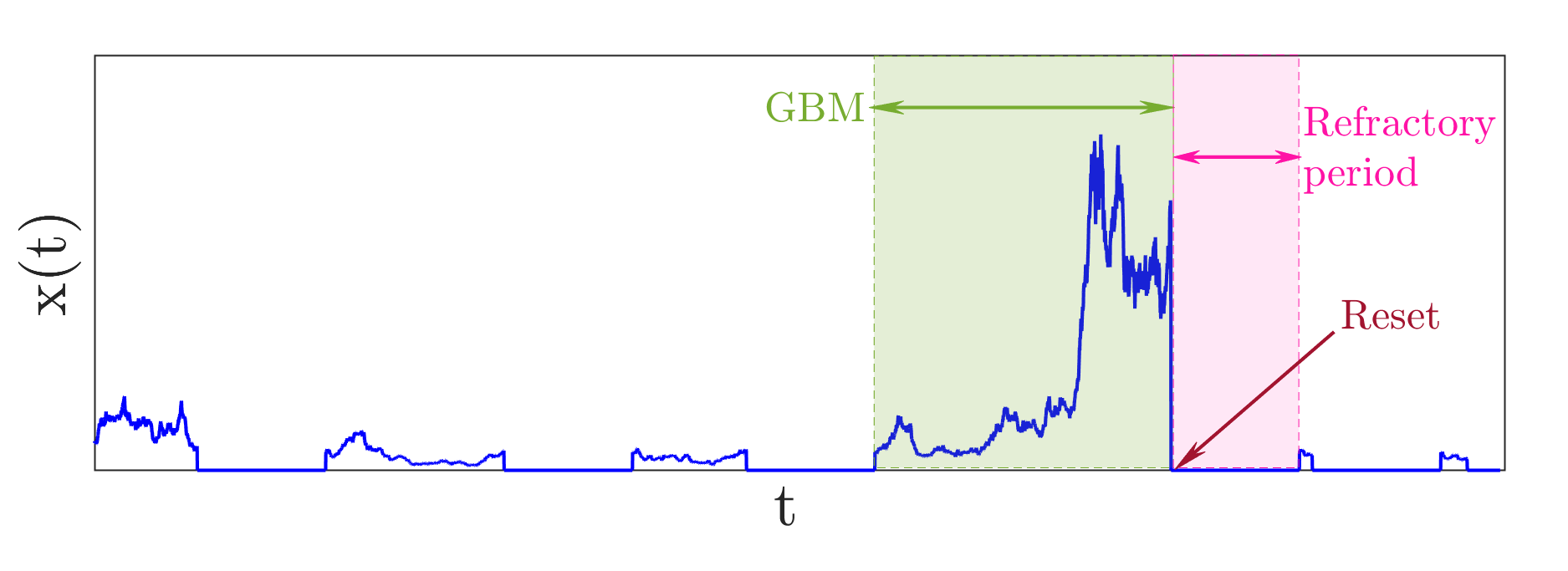}
     \caption{Schematic diagram of periodic active dynamics (GBM) (highlighted in green shaded area), reset (shown with the brown arrow) and refractory period (highlighted in pink shaded area). These stages are comparable with the wet patch, cessation of rain and dry patch indicated in Fig.~\ref{fig1}. } \label{fig3}
\end{figure}

%\sout{To account for this feature, we introduce a refractory period following each resetting event. During this period, the rainfall intensity remains zero, and the stochastic dynamics is suspended. The process resumes only after the refractory period has elapsed. Consequently, one complete rainfall cycle.}

In Fig.~\ref{fig3}, we show a schematic diagram of a typical trajectory that can be obtain from our stochastic resetting model (discussed in the next sub-section~\ref{subsec:stochastic_model}). Here we can identify wet patch, dry patch and cessation of rain shown in Fig.~\ref{fig1} as the active dynamics (modeled by GBM process), refractory period and resetting event. In the present model, the durations of the active and refractory phases are assumed to be statistically independent. Their probability distributions are taken directly from the observed wet and dry patch statistics obtained in Sec.~\ref{subsec:waiting_time}. Thus, the empirically determined parameters $\beta$, $\alpha$ provide the temporal characteristics of the resetting and refractory processes.

An additional motivation for the choice of the underlying stochastic dynamics comes from the observed distribution of nonzero rainfall intensities, which is approximately Log-Normal~\cite{ghoshdastider2025kolmogorov,kedem1987lognormality,cho2004comparison,foster2006precipitable}. Since geometric Brownian motion naturally generates a Log-Normal probability distribution while preserving the positivity of the stochastic variable, it provides a suitable description of rainfall intensity during the active phase~\cite{PhysRevE.104.014121}. Earlier, geometric Brownian motion subjected to resetting (in the absence of refractory period) has also been used to characterize income dynamics \cite{jolakoski2023first,stojkoski2022income,PhysRevE.104.014121}. In what follows, we briefly review geometric Brownian motion and introduce the relevant model parameters.

%%%%%%%%%%%%%%%%%%%%%%%%%%%%%%%%%%%%%%%%%%%%%%%%%%%%%%%%%%%%%%
\subsection{Stochastic model of rainfall intermittency}
\label{subsec:stochastic_model}
%%%%%%%%%%%%%%%%%%%%%%%%%%%%%%%%%%%%%%%%%%%%%%%%%%%%%%%%%%%%%%

We consider $x(t)$ to represent the dimensionless instantaneous rainfall intensity at time $t$, defined as $x(t)=I(t)/I_c$, where $I(t)$ is the observed rainfall intensity and $I_c=1~\mathrm{mm}/(30~\mathrm{min})$ is the reference intensity corresponding to an average rainfall rate of $2~\mathrm{mm/h}$. The dynamics of the system alternates between an active stochastic phase and an inactive refractory phase. During the active phase, the rainfall intensity evolves according to geometric Brownian motion, described by the stochastic differential equation~\cite{evans2019effects,evans2020stochastic}

\begin{equation}
dx(t)=\mu x(t)dt+ \sigma x(t) dW_{t},
\label{eq:GBM_rainfall}
\end{equation}
where, $\mu$ is the drift coefficient, $\sigma$ represents the strength of stochastic fluctuations, and $W_t$ is a standard Wiener process. The solution of Eq.~\eqref{eq:GBM_rainfall}, starting from an initial rainfall intensity $x_0>0$, is
\begin{equation}
x(t)=x_0\exp\left[
\left(\mu-\frac{\sigma^2}{2}\right)t+\sigma W_t
\right].
\label{eq:GBM_solution}
\end{equation}
The corresponding probability density is Log-Normal in nature and is given by
\begin{equation}
G(x,t|x_0)=
\frac{1}{x\sqrt{2\pi\sigma^2t}}
\exp\left[
-\frac{
\left(\ln(x/x_0)-at\right)^2
}{
2\sigma^2t
}
\right],
\label{eq:GBM_propagator}
\end{equation}
where the drift parameter $a$ is defined as
\begin{equation}
a=\mu-\frac{\sigma^2}{2}.
\label{eq:log_drift}
\end{equation}

The active stochastic dynamics continues for a random duration drawn from the wet patch distribution $p_w(t_{w})$ given in Eq.~\eqref{eq:wet_pdf}. At the end of this interval, a resetting event takes place and the rainfall intensity becomes nearly zero (for the theoretical analysis, we will assume a small non-zero value for the same). The system then enters the refractory phase, during which 
\begin{equation}
x(t)=x_0,
\label{eq:refractory_state}
\end{equation}
where $x_0>0$ represents the initial intensity as well as the intensity to which the system resets after each resetting event and stays during the refractory periods. Note that, as evident from Eq.~\eqref{eq:GBM_solution}, $x_0$ appears as a multiplicative factor, while in the GBM propagator [Eq.~\eqref{eq:GBM_propagator}], it enters through the logarithmic term $\ln(x/x_0)$. Consequently, setting $x_0=0$ directly would lead to mathematical singularities and is therefore not permissible. To avoid this issue, we retain $x_0$ explicitly throughout the analytical calculations presented in Secs.~\ref{sec4}-\ref{sec5}, while a small but finite positive value of $x_0$ is adopted for the numerical results in Sec.~\ref{sec6}.

The duration of this inactive phase is independently drawn from the dry patch distribution $p_d(t_{d})$ given in Eq.~\eqref{eq:dry_pdf}. Once the refractory period is completed, the active dynamics resumes from the reset intensity $x_0$. Thus, the complete stochastic evolution consists of repeated cycles of geometric Brownian motion, resetting and refractory dynamics. The probability density of the active patch duration and the refractory period duration are independently specified by the empirical statistical analysis of observed rainfall data.

The stochastic model is therefore completely specified by the parameters $\mu$ and $\sigma$ governing the active dynamics, together with the parameters $\beta$ and $\alpha$ describing the empirical waiting time distributions. In the following section, we employ renewal theory to derive the time dependent and stationary probability distributions of rainfall intensity.

\section{Renewal formulation and steady state probability distribution}
\label{sec4}

The rainfall process considered here consists of alternating wet and dry intervals. During a wet interval, the rainfall intensity evolves stochastically according to geometric Brownian motion (GBM). At the end of this interval, the intensity is reset to zero and the system enters a dry or refractory state. The process remains inactive for a random duration before the next wet interval begins. Since the wet and dry durations are assumed to be statistically independent, the evolution can be treated as a renewal process with two alternating stages.

%-----------------------------------------------------------
\subsection{ Survival probabilities and mean active and refractory durations}
\label{subsec:waiting_times}
%-----------------------------------------------------------

Before calculating the full PDF of this system using renewal theory, we define their corresponding survival probabilities. Survival probability denotes the probability that the system remains in the respective (either in wet or dry) stages up to time $t$, namely \cite{redner2001}

\begin{equation}
S_w(t)=\int_t^\infty p_w(u) du
=\frac{\Gamma\left(\beta^{-1},(t)^\beta\right)}{\Gamma(\beta^{-1})},
\label{eq:wet_survival}
\end{equation}

and

\begin{equation}
S_d(t)=\int_t^\infty p_d(u)\,du
=\frac{\Gamma\left(\alpha^{-1},(t)^\alpha\right)}{\Gamma(\alpha^{-1})},
\label{eq:dry_survival}
\end{equation}

where $\Gamma(a,z)$ denotes the upper incomplete Gamma function. The mean durations of the two stages are obtained by integrating their respective survival probabilities. They are given by \cite{redner2001}

\begin{equation}
\langle T_w\rangle
=\int_0^\infty S_w(t) dt
=\frac{\Gamma(2/\beta)}{\Gamma(1/\beta)}
\label{eq:mean_wet}
\end{equation}
and
\begin{equation}
\langle T_d\rangle = \int_0^\infty S_d(t)dt
=\frac{\Gamma(2/\alpha)}{\Gamma(1/\alpha)}.
\label{eq:mean_dry}
\end{equation}
Thus, the mean duration $T_{c}$ of a complete renewal cycle is given by
\begin{equation}
\langle T_c\rangle = \langle T_w\rangle+\langle T_d\rangle.
\label{eq:mean_cycle}
\end{equation}

%-----------------------------------------------------------
\subsection{ Probability density function from renewal theory}
\label{subsec:renewal_pdf}
%-----------------------------------------------------------

We now consider the probability density of the rainfall intensity $x$. At the beginning of each wet interval, the intensity is initialized at $x_0$ where the system was resting in the previous refractory period and subsequently evolves according to the GBM introduced in Eq.~\eqref{eq:GBM_rainfall}. The corresponding transition probability density is the GBM propagator $G(x,t|x_0)$ [Eq.~\eqref{eq:GBM_propagator}]. The propagator describes the probability density of the rainfall intensity after an elapsed wet time $t$, conditioned on the intensity starting at $x_0$.

In order to compute the PDF of this system, we employ last renewal approach~\cite{PhysRevLett.106.160601,evans2018run,PhysRevE.91.052131,pal2016diffusion}. Here, we need to consider three different situations which give raise to three distinct terms in the full PDF of the system. The first term accounts for those trajectories which have not encountered any resetting event till $t$. The probability that the system is still in the wet stage at an elapsed time $t$ is $S_w(t)$. Consequently, the probability density associated with the active stage, measured from the beginning of a renewal cycle, is

\begin{equation}
P_1(x,t)=S_w(t)G(x,t|x_0).
\label{eq:active_occupation}
\end{equation}

The second term arises due to those trajectories which have encountered the last reset as well as the last refractory period and no other reset or refractory event afterwards. It can be written as

\begin{equation}
\begin{aligned}
P_{2}(x,t) ={}& \int_0^{t} d\tau_{l}\, K(\tau_{l})
\int_0^{t-\tau_{l}} d\tau_{2}\, p_d(\tau_{2})\\
&\times S_{w}(t-\tau_{l}-\tau_{2})
G(x,t-\tau_{l}-\tau_{2}).
\end{aligned}
\label{eq:P2}
\end{equation}

Here, this second term integrates over the last reset time $\tau_{l}$ and a refractory period of duration $\tau_{2}$. This last reset and refractory event happens before $t$ leaving the system a period of $t-\tau_{l}-\tau_{2}$ to reach $x$ from the reset position at $x_{0}$. Here, $K(t)$ represents the renewal density, i.e. $K(t)dt$ gives the expected number of wet patch terminations in the interval $[t,t + dt]$, including the termination of the initial wet period (see Appendix.~\ref{K(t) derivation}).

The third term accounts for the situation when the system encounters the last reset event and still stuck in the refractory period at $t$ with a frozen intensity $x_0$. This contribution can be written as

\begin{equation}
    P_{3}(x,t)=\int_0^{t} d \tau_{l} K(\tau_{l})
    \int_{t-\tau_{l}}^{\infty} d\tau_{2}  p_d(\tau_{2}) \delta (x-x_{0}).    \label{eq:P3}   %\frac{1}{\langle T_{c} \rangle} 
\end{equation}

During the dry stage, the rainfall intensity remains frozen at the reset position $x_{0}$. Therefore, the contribution of the refractory stage to the probability density is concentrated at the position $x=x_{0}$. So, here after the last reset at $\tau_{l}$, the system encounters a refractory period of duration $\tau_{2}$ which has not finished at time $t$ leaving the system at the resetting position at $x_{0}$.

We can therefore obtain the full PDF $P(x,t)$ at time $t$ by adding these three contributions together leaving 

\begin{widetext}
\begin{multline}
    P(x,t)=P_{1}(x,t) + P_{2}(x,t) + P_{3}(x,t)\\
          =S_w(t)G(x,t|x_0) +  \int_0^{t} d \tau_{l} K(\tau_{l}) \int_0^{t-\tau_{l}} d\tau_{2}  p_d(\tau_{2}) S_{w}(t-\tau_{l}-\tau_{2}) G(x,t-\tau_{l}-\tau_{2})
          + \int_0^{t} d \tau_{l} K(\tau_{l})
          \int_{t-\tau_{l}}^{\infty} d\tau_{2}  p_d(\tau_{2}) \delta (x-x_{0}). \label{full_PDF}
\end{multline}
\end{widetext}

Solving this Eq.~\eqref{full_PDF} numerically, we can get the PDF of the system at any time $t$ and the rainfall amplitude $x$. Note that for exponential waiting times, $K(t)$ is time independent and equations are easier to tackle. However, for our system with stretched exponential waiting times, it is time dependent and one would need to resort to some approximations. For instance, in the long time, $K(t \rightarrow \infty)= \frac{1}{\langle T_{c} \rangle}$ (argued in the Appendix \ref{app:stationary_pdf}) which allows us to solve Eq.~\eqref{full_PDF} numerically and obtain the same results as using the steady state PDF (Sec.~\ref{subsec:steady_state}) presented in Sec.~\ref{subsec:pdf_comparison}.

%-----------------------------------------------------------
\subsection{Steady state probability distribution}
\label{subsec:steady_state}
%-----------------------------------------------------------

The steady state probability distribution can be obtained by taking the long time limit of the time dependent probability distribution given in Eq.~\eqref{full_PDF}. For that we express Eq.~\eqref{full_PDF} in the Laplace space~(\ref{app:laplace_transform}) and then take long time limit (\ref{app:stationary_pdf}) to obtain the stationary PDF of this system as 

%\begin{widetext}
\begin{equation}
P_{\mathrm{ss}}(x|x_0)
=
\frac{1}{\langle T_c\rangle}
\int_0^\infty S_w(t)G(x,t|x_0)dt
+
\frac{\langle T_d\rangle}
{\langle T_c\rangle}\delta(x-x_0).
\label{eq:stationary_full}
\end{equation}
%\end{widetext}

Equation~(\ref{eq:stationary_full}) consists of a continuous contribution associated with the stochastic evolution of rainfall intensity during wet periods and a singular contribution at the reset value $x_0$ associated with the dry periods. Using Eq.~(\ref{eq:stationary_full}), we have numerically obtained the stationary PDFs for different $\alpha$ and $\beta$ values and compared that with the observed rainfall data in Sec.~\ref{subsec:pdf_comparison}. 

An important consequence of Eq.~\eqref{eq:stationary_full} is that the relative weights of the continuous and singular contributions are determined by the mean durations of the wet and dry periods. In particular, the fractions of time spent in the wet and dry states are given by

\begin{equation}
f_w=\frac{\langle T_w\rangle}{\langle T_c\rangle}
\quad\&\quad
f_d=\frac{\langle T_d\rangle}{\langle T_c\rangle},
\end{equation}
respectively, with $f_w+f_d=1$. While the wet patch dynamics determines the shape of the continuous component, the dry patch statistics influence its relative weight through the mean cycle duration and determine the weight of the singular contribution. Consequently, even when the underlying stochastic dynamics during wet periods remains unchanged, variations in the dry patch statistics can substantially modify the stationary rainfall distribution.

%===========================================================
\section{Moments and asymptotic properties of the stationary distribution}
\label{sec5}
%===========================================================

The stationary probability distribution derived in the previous section provides a complete statistical description of the rainfall intensity within the proposed model at large time limit. To characterize its quantitative properties further, we now calculate the moments of the stationary distribution and investigate the conditions under which they remain finite. These results show how stochastic growth during wet periods competes with the random termination of rainfall events.

%-----------------------------------------------------------
\subsection{General expression for the stationary moments}
\label{subsec:stationary_moments}
%-----------------------------------------------------------
As the dynamics of wet patch is being model as GBM, we start with evaluating the moments from its Log-Normal propagator. For any positive probability distribution function $f(x)$, we can calculate its $n$-th moment by evaluating this integral

\begin{equation}
\int_0^\infty x^nf(x) dx.
\label{eq:moment_def}
\end{equation}

Using this, we obtain the moments of the GBM process as 

\begin{equation}
\int_0^\infty x^nG(x,t|x_0)\,dx
=
x_0^n\exp(\lambda_nt),
\label{eq:GBM_moment}
\end{equation}
where,
\begin{equation}
\lambda_n
=
n\mu+\frac{n(n-1)}{2}\sigma^2.
\label{eq:lambda_n}
\end{equation}
The $n$-th moment of the rainfall intensity  can be obtained from the steady state PDF (Eq.~\eqref{eq:stationary_full}) as follows
\begin{multline}
    \langle x^{n}\rangle_{ss}=\int_0^\infty x^nP_{\mathrm{ss}}(x|x_{0}) dx\\
    =\frac{1}{\langle T_{c} \rangle} \int_0^\infty S_w(t)\left[\int_0^\infty x^nG(x,t|x_0) dx \right]dt + \frac{\langle T_{d} \rangle}{\langle T_{c} \rangle} x_{0}^{n} \\
    =\frac{x_{0}^{n}}{\langle T_c \rangle} \int_{0}^{\infty} \exp(\lambda_{n}t) S_{w}(t) dt + \frac{\langle T_{d} \rangle}{\langle T_{c} \rangle} x_{0}^{n} .\label{eq:stationary_moment}
\end{multline}

The second term in Eq.~\eqref{eq:stationary_moment}, is constant for a particular system and only depend on the fraction of the time spent in the dry patch and resetting position. So, the stationary moments are determined by the competition between the growth of the GBM moments and the probability of remaining in the wet stage. The dry patch statistics enter through the average cycle time $\langle T_c \rangle$, whereas the convergence of the positive moments is controlled by the wet patch survival probability. For the stretched exponential wet patch distribution,  Eq.~\eqref{eq:stationary_moment} becomes

\begin{equation}
\langle x^n\rangle_{\mathrm{ss}}
=
\frac{x_0^n}{\langle T_{c} \rangle \Gamma(1/\beta)}
\int_0^\infty
e^{\lambda_nt}s
\Gamma\left(\frac{1}{\beta}, t^\beta\right) dt + \frac{\langle T_{d} \rangle}{\langle T_{c} \rangle} x_{0}^{n},
\label{eq:moment_incomplete_gamma}
\end{equation}

which allows us to compute the moments of  any order $n$ in stationary state. In particular, the mean and the second moment of the rainfall intensity read

\begin{equation}
\langle x\rangle_{\mathrm{ss}}
=
\frac{x_0}{\langle T_{c} \rangle}
\int_0^\infty e^{\mu t}S_w(t) dt + \frac{\langle T_{d} \rangle}{\langle T_{c} \rangle} x_{0} 
\label{eq:mean_rainfall}
\end{equation}

and

\begin{equation}
\langle x^2\rangle_{\mathrm{ss}}
=
\frac{x_0^2}{\langle T_{c} \rangle}
\int_0^\infty
e^{(2\mu+\sigma^2)t}S_w(t)dt + \frac{\langle T_{d} \rangle}{\langle T_{c} \rangle} x_{0}^{2}, 
\label{eq:second_rainfall}
\end{equation}
respectively.

%-----------------------------------------------------------
\subsection{Convergence of the stationary moments}
\label{subsec:moment_convergence}
%-----------------------------------------------------------

The existence of a normalized stationary probability distribution does not necessarily imply that all its moments are finite. This distinction is particularly important for stretched exponential waiting time distributions with $0<\beta<1$. To investigate the convergence of Eq.~\eqref{eq:stationary_moment}, we consider the large time behavior of the wet patch survival probability. The asymptotic expansion of the upper incomplete Gamma function can be expressed as 

\begin{equation}
\Gamma\left(\frac{1}{\beta},t^\beta\right)
\sim t^{1-\beta}e^{-t^\beta}, 
%\Gamma(q,z)\sim z^{q-1}e^{-z},
\qquad t\rightarrow\infty
\end{equation}

so that

\begin{equation}
S_w(t)
\sim
\frac{1}{\Gamma(1/\beta)}
\left(t\right)^{1-\beta}
\exp\left[-\left(t\right)^\beta\right],
\qquad t\rightarrow\infty
\label{eq:survival_asymptotic}
\end{equation}

Consequently, the integrand in the first term of Eq.~\eqref{eq:stationary_moment} behaves asymptotically as

\begin{equation}
e^{\lambda_nt}S_w(t)
\sim
\frac{1}{\Gamma(1/\beta)}
\left(t\right)^{1-\beta}
\exp\left[
\lambda_nt-\left(t\right)^\beta
\right].
\label{eq:moment_integrand_asymptotic}
\end{equation}

The convergence is therefore determined by the relative growth of the two terms in the exponential and three distinct regimes emerge depending on the $\beta$ value.\\

\noindent\textbf{(i) Stretched Exponential ($0<\beta<1$):} In this case, $t$ grows faster than $t^\beta$ for large $t$. Therefore, if $\lambda_n>0$, the positive linear term dominates and the integral diverges. If $\lambda_n<0$, the integrand decays exponentially and the integral converges. At the boundary $\lambda_n=0$, the stretched exponential decay is sufficient to ensure convergence. Thus,
\begin{equation}
% 0<\beta<1:
% \qquad
\langle x^n\rangle_{\mathrm{ss}}<\infty
\quad\Longleftrightarrow\quad
\lambda_n\leq 0.
\label{eq:convergence_beta_less}
\end{equation}
Using Eq.~\eqref{eq:lambda_n}, this condition becomes
\begin{equation}
\mu+\frac{n-1}{2}\sigma^2\leq 0.
\label{eq:convergence_parameter}
\end{equation}

\noindent\textbf{(ii) Exponential ($\beta=1$):} For $\beta=1$, the survival probability of the wet patch (Eq.~\eqref{eq:wet_survival}) is reduced to

\begin{equation}
S_w(t)=e^{-t}.
\end{equation}

The moment integral then takes the form

\begin{equation}
\int_0^\infty e^{\lambda_nt}S_w(t)dt
=
\int_0^\infty
e^{-(1-\lambda_n)t}dt.
\end{equation}

It converges provided that

\begin{equation}
% \beta=1:
% \qquad
\lambda_n<1.
\label{eq:convergence_beta_equal}
\end{equation}

\noindent\textbf{(iii) Compressed Exponential ($\beta>1$):} For $\beta>1$, the term $t^{\beta}$ dominates any finite linear contribution $\lambda_nt$ at sufficiently large times. Therefore, all positive integer moments remain finite for finite values of the GBM parameters

\begin{equation}
% \beta>1:
% \qquad
\langle x^n\rangle_{\mathrm{ss}}<\infty
\quad\text{for every finite }\lambda_n.
\label{eq:convergence_beta_greater}
\end{equation}

For convenience, we have summarized the convergence conditions in Table~\ref{tab:moment_convergence}.

\begin{table}[!ht]
\centering
\caption{Convergence conditions for the positive stationary moments of the rainfall intensity:}
\label{tab:moment_convergence}
\begin{tabular}{c c}
\hline\hline
Wet patch exponent & Condition for finite $n$th moment\\
\hline
$0<\beta<1$ & $\lambda_n\leq 0$\\[2mm]
$\beta=1$ & $\lambda_n<1$\\[2mm]
$\beta>1$ & Any finite $\lambda_n$\\
\hline\hline
\end{tabular}
\end{table}

The above results have an important implication for the rainfall data considered in this work. The measured wet patch duration exponents lie approximately in the interval $0.34\leq\beta\leq0.77$, corresponding to the regime $0<\beta<1$. In this regime, the existence of finite stationary moments requires $\lambda_n\leq0$. In terms of the drift parameter $a$ (see Eq.~\eqref{eq:log_drift}), we can write

%\begin{align}
  %a=\mu-\sigma^2/2
%\end{align}

\begin{equation}
\lambda_n
=
na+\frac{n^2\sigma^2}{2}.
\end{equation}

Thus, for $a\geq0$ and $\sigma>0$, $\lambda_n>0$ for every $n>0$, and the idealized model predicts divergent positive stationary moments. This does not prevent the stationary probability distribution itself from being normalized. Rather, it indicates that its far tail is sufficiently broad that its positive moments do not exist. In a finite observational record, empirical moments will of course remain finite because the available sample has a finite maximum observed intensity and duration.

%-----------------------------------------------------------
\subsection{Asymptotic behavior of the stationary distribution}
\label{subsec:stationary_asymptotics}
%-----------------------------------------------------------

The stationary distribution also provides information about the probability of observing unusually large rainfall intensities. To investigate this behavior, we compute the asymptotic form of the continuous part of the stationary PDF [Eq.~\eqref{eq:stationary_full}]. For that, let us define the continuous part of the stationary probability distribution $P_{\mathrm{ss}}^{(c)}$ as
\begin{equation}
P_{\mathrm{ss}}^{(c)}=
\frac{1}{\langle T_c\rangle}
\int_0^\infty S_w(t)G(x,t|x_0)dt.
\label{cont_stationary_pdf}
\end{equation}

Introducing a logarithmic variable $y$ as $y=\ln\left(\frac{x}{x_0}\right)$, we can rewrite $P_{\mathrm{ss}}^{(c)}$ in Eq.~\eqref{cont_stationary_pdf} as

\begin{equation}
P_{\mathrm{ss}}^{(c)}(x)
=
\frac{1}{\langle T_{c} \rangle x\sqrt{2\pi\sigma^2}}
\int_0^\infty
\frac{S_w(t)}{\sqrt{t}}
\exp\left[
-\frac{(y-at)^2}{2\sigma^2t}
\right]dt.
\label{eq:stationary_log_integral}
\end{equation}
This representation makes explicit the role of the GBM drift and diffusion in determining the tail of the stationary distribution. In what follows, we will be interested to obtain the asymptotic form of continuous part of the stationary distribution which we define as $P^{(c)}_{ss}(x\rightarrow \infty)\equiv \mathcal{P}_{\mathrm{ss}}^{(c)}(x)$. \\

\noindent\textbf{(1) Exponential stretch ($0<\beta<1$):} In this case, the large survival probability $t$ contains the stretched exponential factor $\exp[-(t)^\beta]$. For this, we get three different regimes depending on the value of $a$.\\

\noindent\textbf{(i) $\textbf{a>0}$:} In this case, large values of $y$ are predominantly associated with long wet intervals for which $y$ can be considered closer to $at$. To obtain the asymptotic distribution we consider the leading dependence of the continuous part of the stationary probability density $P^{(c)}_{ss}$ which can be expressed as 

\begin{equation}
\mathcal{P}_{\mathrm{ss}}^{(c)}(x)
\sim \frac{1}{x} \exp{
\left[-\left (
\frac{\ln(x/x_0)}{a} \right)^\beta
\right] },  \label{eq:tail_positive_a}
\end{equation}

up to sub leading terms and here the tail is of stretched exponential nature in $\ln x$. \\ 

\noindent\textbf{(ii) $\textbf{a=0}$:}
Here, large values of $y$ arise from fluctuations against the diffusive spread of the logarithmic GBM variable. In this case, we found the leading tail behavior as

\begin{equation}
\mathcal{P}_{\mathrm{ss}}^{(c)}(x)
\sim \frac{1}{x} \left[\ln(\frac{x}{x_{0}})\right]^\frac{3(1-\beta)}{1+\beta}
\exp{\left[-C_{1} \left( \ln(x/x_0)\right)^{2\beta/(1+\beta)}\right]},
\label{eq:tail_zero_a}
\end{equation}

where

\begin{equation}
C_1
=
(\beta+1)
\left(\frac{1}{2\beta\sigma^2}\right)^{\beta/(1+\beta)}.
\end{equation}

\noindent\textbf{(iii) $\textbf{a<0}$:} In this scenario, we find a power law tail for the stationary distribution

\begin{equation}
\mathcal{P}_{\mathrm{ss}}^{(c)}(x)
\sim x^{-1-\frac{2 |a|}{\sigma^2}} \left( \ln x\right)^{1-\beta} \exp{\left[-C_{2}\left(\ln x \right)^{\beta} \right]},
\label{eq:tail_negative_a}
\end{equation}

where $C_{2}$ is a constant.

These expressions describe the leading tail behavior; algebraic pre factors are not included. They show that the tail of the stationary rainfall intensity distribution is not generally a simple exponential in $x$. Instead, due to the interplay between the stochastic growth of the rainfall intensity and the stretched exponential statistics of wet patch duration, we obtain Log-Normal behavior.\\

\noindent\textbf{(2) Exponential ($\beta=1$):} In this case, the PDF is of the form of an exponential and for that we obtain a pure power law tail behaviour as

\begin{equation}
\mathcal{P}_{\mathrm{ss}}^{(c)}(x)
\sim x^{-\zeta},
\label{eq:tail_beta_1}
\end{equation}

where 

\begin{equation}
\zeta = 1- \frac{a-\sqrt{a^2 + \sigma^2}}{\sigma^2}.
\end{equation}

A similar form of the steady state was also derived in the context of GBM under exponential resetting \cite{PhysRevE.104.014121}. \\

\noindent\textbf{(3) Compressed Exponential ($\beta>1$):}

For $\beta>1$ case, we obtain the asymptotic tail behaviour as follows

\begin{equation}
\mathcal{P}_{\mathrm{ss}}^{(c)}(x)
\sim \frac{1}{x} \exp{
\left[- C_{3} \left(\ln x \right)^{\frac{2 \beta}{\beta +1}}\right]}.
\label{eq:tail_beta_greater_1}
\end{equation}

For this case, the tail decays faster than pure power law scenario.

The above asymptotic expressions are particularly relevant to the observed data, for which the fitted values of $a$ are reported to be nonnegative. They provide a basis for examining the tail behavior of the theoretical distributions against the empirical rainfall intensity distributions. This is discussed next.

%%%%%%%%%%%%%%%%%%%%%%%%%%%%%%%%%%%%%%%%%%%%%%%%%%%%%%%%%%%%%%%%%%%%%%%

%===========================================================
\section{Comparison of the theoretical predictions with observed rainfall data}
\label{sec6}
%===========================================================

%Having obtained the stationary probability distribution and its statistical properties, we now examine how well the proposed stochastic resetting model describes the observed rainfall data. 

Having established the stationary probability distribution and its associated statistical properties, we now show how the proposed stochastic resetting framework can be useful to describe the statistical features of observed rainfall. For this purpose, we use the half hourly observed rainfall data from $700$ stations distributed across North-East India, covering the geographical region between $26.05^\circ\mathrm{N}$ and $26.95^\circ\mathrm{N}$, and $88.05^\circ\mathrm{E}$ and $94.95^\circ\mathrm{E}$, over the period of May to October month of each year that spans from $2001-2020$ which have been obtained from a NASA project known as ``Integrated Multi-satellitE Retrievals for Global Precipitation Measurement'' (GPM IMERG)~\cite{datasets}, NASA, USA. The wet and dry patch statistics extracted from these records provide the input parameters for the stochastic model considered in our work.

%-----------------------------------------------------------
\subsection{Comparison of stationary rainfall intensity distributions}
\label{subsec:pdf_comparison}
%-----------------------------------------------------------

We first compare the stationary probability distribution obtained from Eq.~\eqref{eq:stationary_full} with the observed rainfall intensity distributions. The model parameters are determined from the statistical characteristics of the corresponding rainfall records. In particular, the wet and dry patch distributions determine the parameters $\beta$ and $\alpha$, respectively, while the parameters $\mu$ and $\sigma$ characterize the stochastic evolution of the rainfall intensity during wet intervals. 

\begin{figure}[h!]
    \centering
        \includegraphics[width=0.45\textwidth]{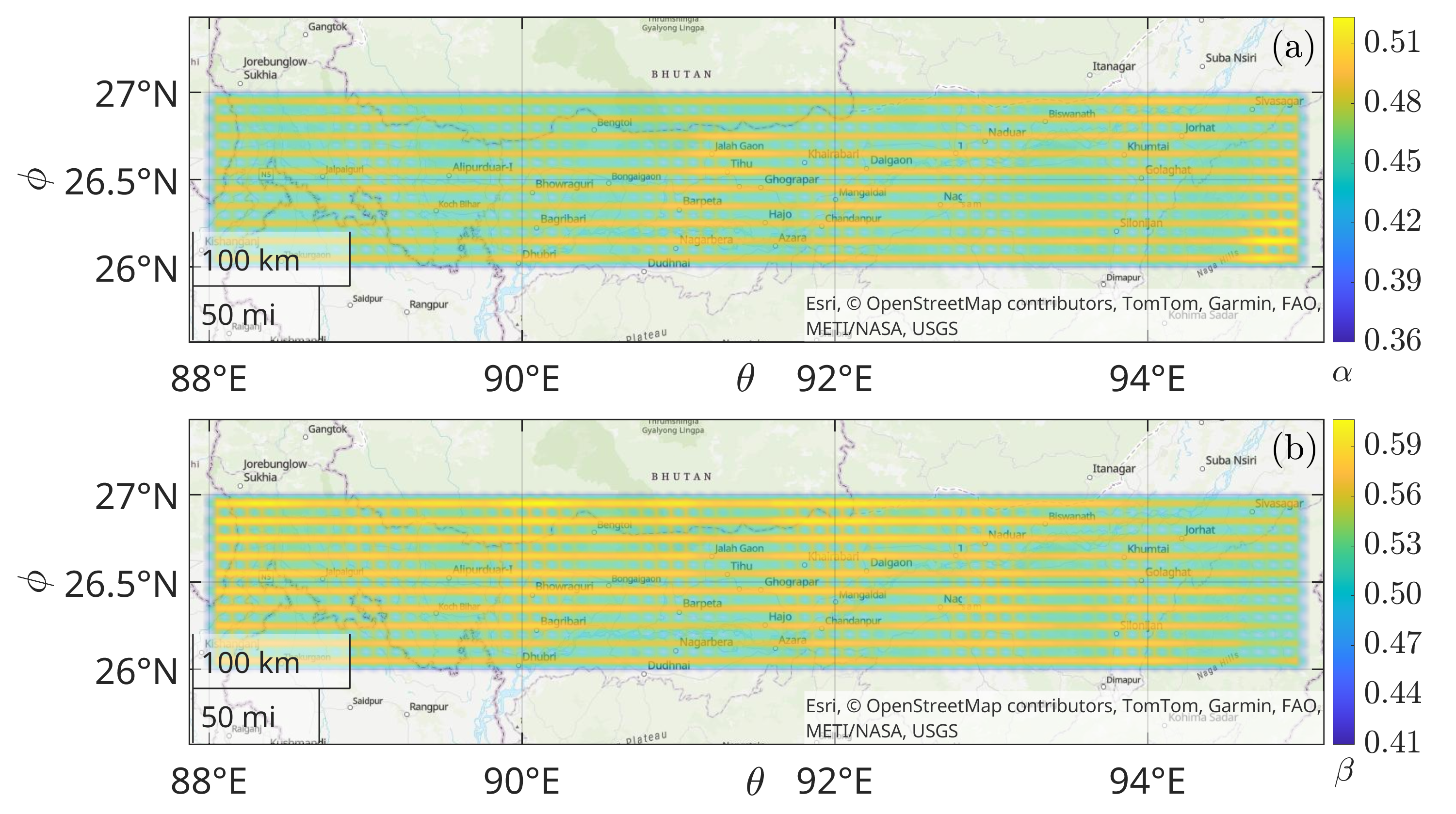}
     \caption{Exponents of wet and dry patch durations characterizing rainfall intermittency, averaged over twenty years ($2001-2020$), across the selected study area. (a) Exponent $\alpha$ associated with the wet patch duration distribution $p_w(t_w)$ and (b) exponent $\beta$ associated with the dry patch duration distribution $p_d(t_d)$ displayed on the geographical map in the $\theta-\phi$ plane. The color bars represent the corresponding exponent values across different rainfall stations. } \label{fig4}
\end{figure}

\begin{figure*}[!htp]
    \centering
    \includegraphics[width=0.99\textwidth]{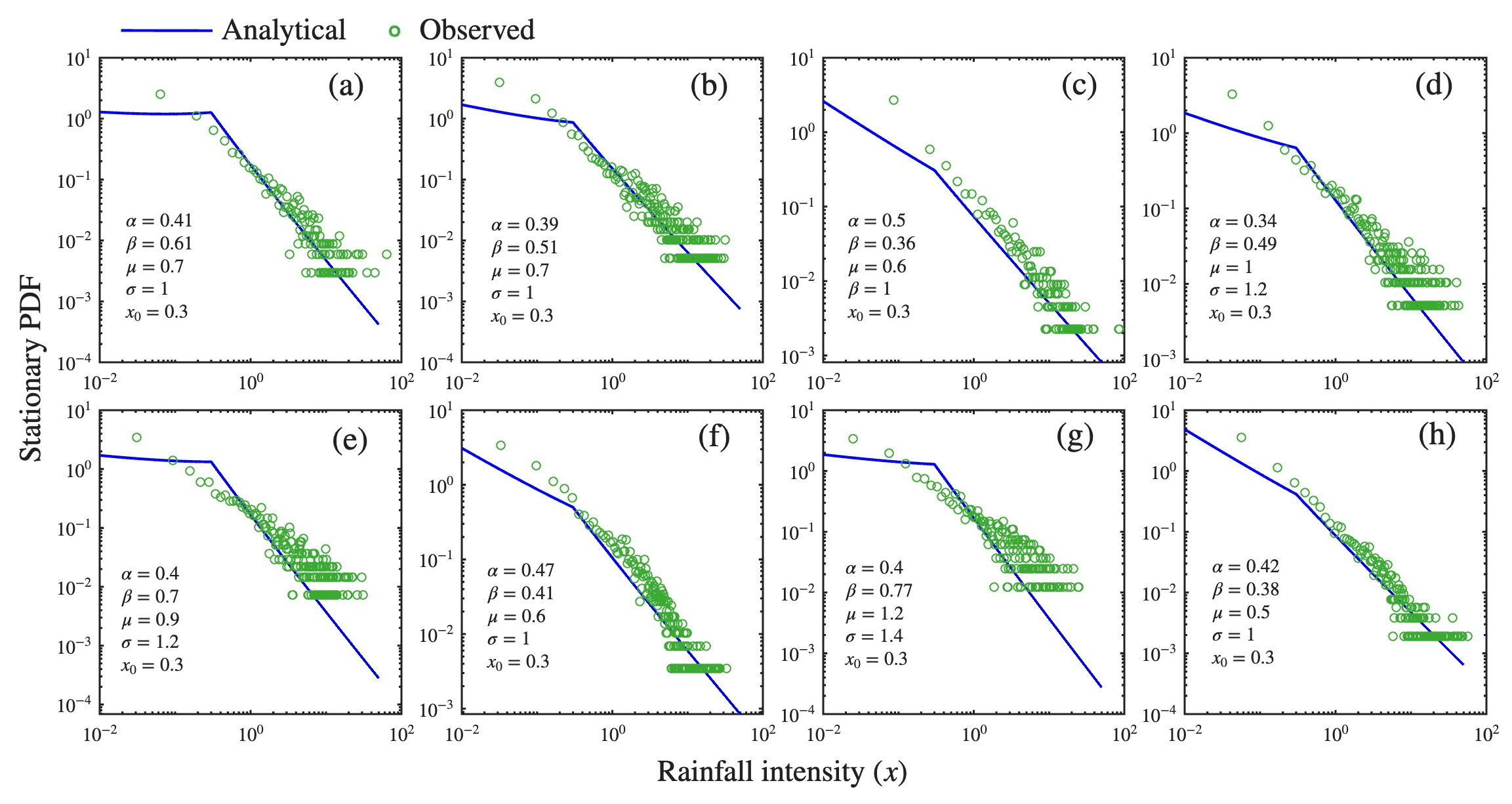}
    \caption{Comparison of the stationary probability distributions obtained from the stochastic resetting model [see Eq.~\eqref{eq:stationary_full}] (solid blue curves) with the observed rainfall intensity distributions (green circles) for eight representative station-year datasets: (a) $26.05^\circ\mathrm{N},90.65^\circ\mathrm{E}$, 2013; (b) $26.15^\circ\mathrm{N},90.15^\circ\mathrm{E}$, 2006; (c) $26.25^\circ\mathrm{N},88.15^\circ\mathrm{E}$, 2002; (d) $26.25^\circ\mathrm{N},89.35^\circ\mathrm{E}$, 2011; (e) $26.75^\circ\mathrm{N},90.25^\circ\mathrm{E}$, 2013; (f) $26.75^\circ\mathrm{N},94.35^\circ\mathrm{E}$, 2017; (g) $26.95^\circ\mathrm{N},90.15^\circ\mathrm{E}$, 2013; and (h) $26.95^\circ\mathrm{N},94.45^\circ\mathrm{E}$, 2015. The analytical result obtained from our stochastic resetting model is able to capture the observed PDF features for different parametric combinations. }
    \label{fig5}
\end{figure*}

Though we have mentioned the averaged $\alpha$ and $\beta$ values (averaged over all $700$ stations over $20$ years) to be $\simeq 0.4$ and $\simeq 0.51$ respectively in Sec.~\ref{subsec:waiting_time}, these values varies depending on the position of the station as well as the year. To understand the variation of these values over different stations, we have shown in Fig. ~\ref{fig4} the averaged $\alpha$ and $\beta$ values over twenty years on the geographic map in the $\theta -\phi$ plane. Figure~\ref{fig4} (a) shows the distribution of $\alpha$ values over different stations and Fig.~\ref{fig4} (b) shows that same for $\beta$ values and their values can be found from their adjacent colorbar respectively. Depending on the variation in $\alpha$ and $\beta$ values, we choose eight different stations to show their PDF obtained from observed data and the same from our stochastic resetting model.

In Fig.~\ref{fig5}, we show the analytical stationary distributions together with the corresponding observed rainfall intensity distributions for eight datasets having different spatial coordinates and year and associated parameters. The solid blue curves represent the stationary distributions obtained from the stochastic resetting model [Eq.~\eqref{eq:stationary_full}], while the green circles denote the empirical distributions extracted from the rainfall time series. The datasets correspond to (a) station $26.05^\circ\mathrm{N},90.65^\circ\mathrm{E}$ in 2013, (b) station $26.15^\circ\mathrm{N},90.15^\circ\mathrm{E}$ in 2006, (c) station $26.25^\circ\mathrm{N},88.15^\circ\mathrm{E}$ in 2002, (d) station $26.25^\circ\mathrm{N},89.35^\circ\mathrm{E}$ in 2011, (e) station $26.75^\circ\mathrm{N},90.25^\circ\mathrm{E}$ in 2013, (f) station $26.75^\circ\mathrm{N},94.35^\circ\mathrm{E}$ in 2017, (g) station $26.95^\circ\mathrm{N},90.15^\circ\mathrm{E}$ in 2013, and (h) station $26.95^\circ\mathrm{N},94.45^\circ\mathrm{E}$ in 2015. Here, we make the observed records dimensionless (as discussed in Sec.~\ref{subsec:stochastic_model}) in order to compare it with our model output. Choice of these stations are based on different values of $\beta$ and $\alpha$ which are obtained for different stations over different years as shown in Fig.~\ref{fig4}. All relevant parameter values are specified in the individual sub-figures of Fig.~\ref{fig5}. In all cases, the initial and reset intensities are taken to be $x_0=0.3$. At this intensity, the analytical PDF (blue curve) exhibits a change in slope, reflecting the presence of a delta function contribution arising from the refractory periods at $x=x_0$ [see the second term of Eq.~\eqref{eq:stationary_full}]. While the values of $\alpha$ and $\beta$ are extracted from the corresponding dataset, the parameters $\mu$ and $\sigma$ are calibrated separately to account for variations across different observed rainfall datasets.

The comparison in Fig.~\ref{fig5} illustrates the scope of the proposed framework in capturing the broad features of the observed rainfall intensity distributions. Unlike a description based on geometric Brownian motion (GBM) alone, our model accounts explicitly for the intermittent nature of rainfall through random wet period termination and subsequent dry intervals. The finite duration of wet spells limits the evolution of the multiplicative intensity fluctuations, while the dry periods contribute a distinct probability weight at the reset intensity. The resulting stationary distribution thus reflects the interplay between fluctuations in rainfall intensity and the temporal organization of wet and dry spells, both of which are essential to describing the observed statistics.

\begin{comment}
The comparison in Fig.~\ref{fig5} shows how the combination of stochastic intensity fluctuations and random wet-dry switching can reproduce the broad features of the observed rainfall intensity distributions. In particular, the model incorporates two distinct sources of variability: the multiplicative fluctuations of the rainfall intensity during wet periods and the random termination and subsequent recovery of rainfall activity. The resulting stationary distribution therefore reflects both the amplitude statistics and the temporal intermittency of the rainfall process.

It is worth emphasizing that an important feature of this comparison is that the model does not describe rainfall intensity through GBM alone. The finite, random duration of the wet stage modifies the distribution of the active process by suppressing trajectories that would otherwise continue to evolve for arbitrarily long times. Furthermore, the subsequent dry interval contributes a finite probability weight at the reset intensity $x_{0}$. Thus, the stationary distribution emerges from the combined effects of stochastic resetting and the finite refractory period, with both mechanisms playing essential roles in shaping the resulting rainfall intensity statistics.
\end{comment}
%-----------------------------------------------------------
\subsection{Dependence of the stationary tail on the drift parameter}
\label{subsec:tail_comparison}
%-----------------------------------------------------------

We next investigate the tail behavior of the stationary distributions. As discussed in Sec.~\ref{sec5}, the parameter $a$ [see Eq.~\eqref{eq:log_drift}] determines the drift of the logarithmic rainfall intensity. From our analysis of PDF obtained from observed rainfall data and that from our stochastic resetting model, we found $a$ should be greater than or equal to $0$. So, the stationary distribution can exhibit different tail behavior depending on whether this parameter is positive or zero. We therefore consider these two cases separately.

\begin{figure}[!ht]
    \centering
    \subfloat{
        \includegraphics[width=0.45\textwidth]{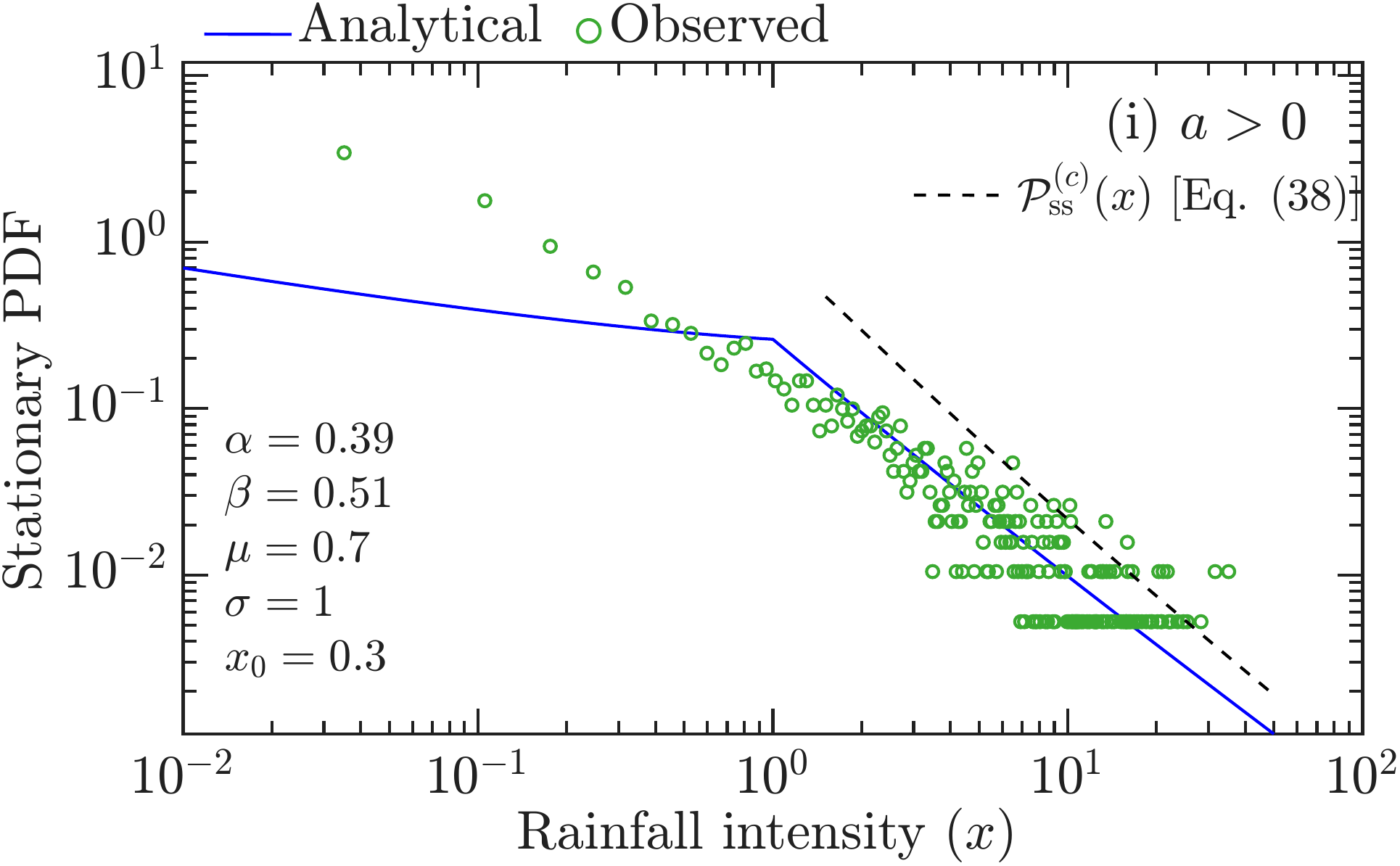}}\\
        
    \subfloat{
        \includegraphics[width=0.45\textwidth]{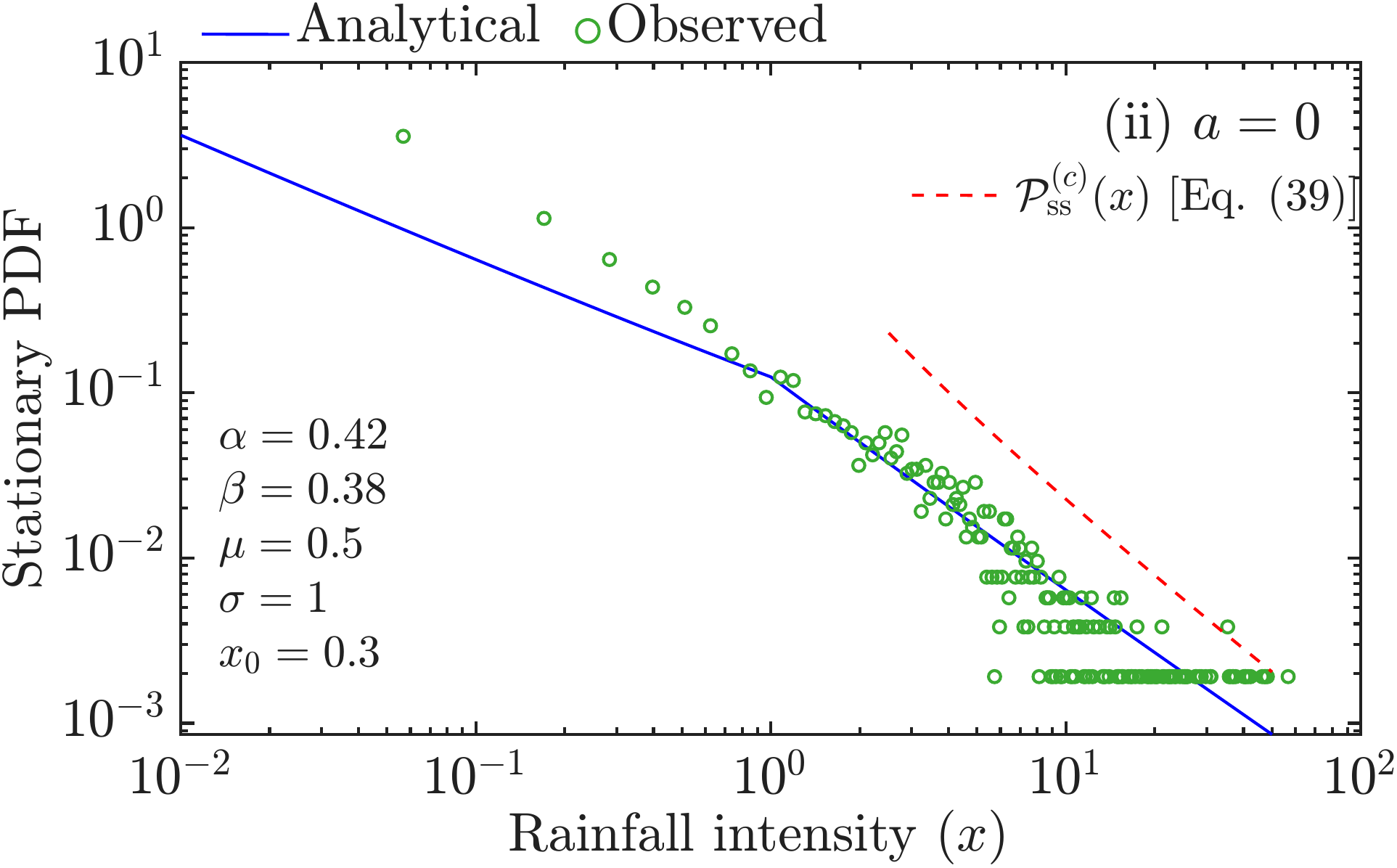}}
    \caption{Comparison of the tail behaviour of the stationary distribution with observed rainfall data depending on the value of drift parameter $a$. (i) Dataset corresponding to station $26.15^\circ\mathrm{N},90.15^\circ\mathrm{E}$ in 2006, for which $a>0$. (ii) Dataset corresponding to station $26.95^\circ\mathrm{N},94.45^\circ\mathrm{E}$ in 2015, for which $a=0$. The dotted curves indicate the asymptotic fits to the tails obtained from Eq.~\eqref{eq:tail_positive_a} ($a>0$, black dotted curve) and Eq.~\eqref{eq:tail_zero_a}($a=0$, red dotted curve). }
    \label{fig6}
\end{figure}

In Fig.~\ref{fig6} we show the analytical and observed distributions for $a>0$ [Fig.~\ref{fig6} (i)] and $a=0$ [Fig.~\ref{fig6} (ii)]. In both cases, the solid blue curves represent the stationary distributions obtained from the model, while the green circles denote the dimensionless observed rainfall data. In Fig.~\ref{fig6} (i), we show the dimensionless observed data of the station $26.15^\circ\mathrm{N},90.15^\circ\mathrm{E}$ of the year 2006 and in Fig.~\ref{fig6} (ii), we present the same for the station $26.95^\circ\mathrm{N},94.45^\circ\mathrm{E}$ of 2015. The dotted curves indicate the corresponding asymptotic fits obtained in Eq.~\eqref{eq:tail_positive_a} [black dotted curve in Fig.~\ref{fig6} (i)] and Eq.~\eqref{eq:tail_zero_a} [red dotted curve in Fig.~\ref{fig6} (ii)]. All the relevant parameters are specified in the sub-figure~\ref{fig6} (i) and \ref{fig6} (ii).

For $a>0$, the logarithmic drift favors the growth of the rainfall intensity during a wet interval. Large intensities can therefore be generated through sufficiently long active periods. The stretched exponential distribution of wet patch durations limits the probability of such long intervals, producing the tail behavior described by Eq.~\eqref{eq:tail_positive_a}. In contrast, when $a=0$, the logarithmic intensity has no systematic drift, and large intensities arise predominantly from stochastic fluctuations. The resulting tail is governed by the competition between the diffusive contribution and the stretched exponential survival probability, as expressed in Eq.~\eqref{eq:tail_zero_a}.

The comparison in Fig.~\ref{fig6} is therefore useful for assessing whether the observed tails are consistent with the two distinct mechanisms predicted by the model. In particular, it allows us to examine whether the drift and diffusion of the active GBM process, together with the empirically determined wet duration statistics, provide a reasonable description of the observed large intensity events.

\begin{figure}[h!]
    \centering
        \includegraphics[width=0.45\textwidth]{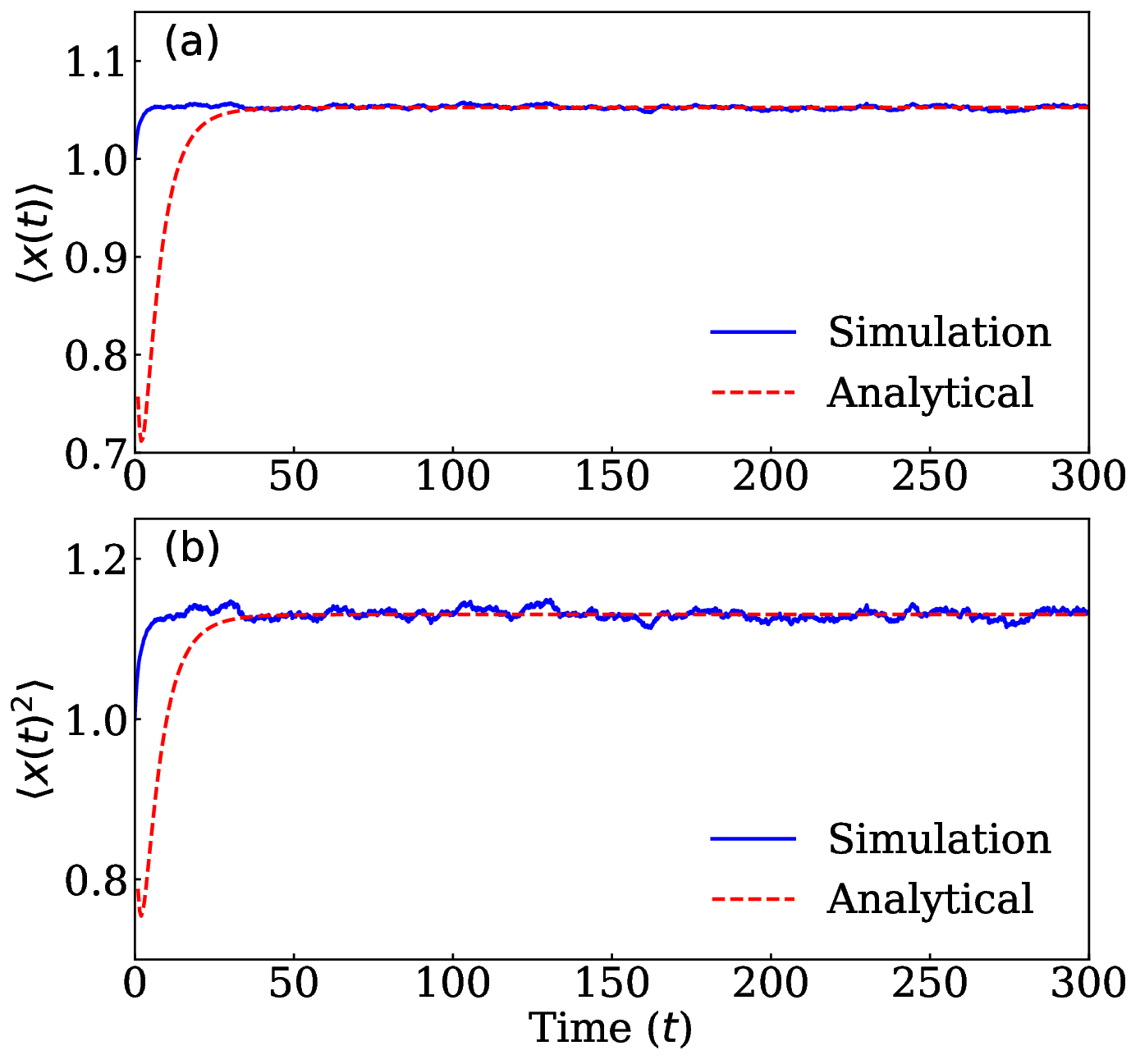}
     \caption{Temporal evolution of the moments obtained analytically
[by solving Eq.~\eqref{full_PDF} and using Eq.~\eqref{eq:moment_def}]
and from numerical simulations of the Langevin equation incorporating
stochastic resetting and refractory periods, as described in
Sec.~\ref{subsec:stochastic_model}. (a) Comparison of the mean rainfall
intensity obtained analytically (red dotted curve) and from numerical
simulations (blue solid curve), showing excellent agreement and
convergence to the same stationary value at long times. (b) Corresponding
comparison of the second moment, demonstrating similarly good agreement
between the analytical predictions and numerical simulations, with both
approaches converging to the same asymptotic value.} \label{fig7}
\end{figure}

\subsection{Comparison of the stationary moments }

Here, we compare the stationary moments of this system procured from the analytical results of our stochastic resetting model with the direct simulation results of the Langevin equation with random reset and refractory periods. For observed rainfall data, $\mu$ and $\sigma$ is always positive, yielding $\lambda_{n}$ to be positive and $0<\beta<1$. In Sec.~\ref{subsec:moment_convergence}, we obtain the conditions of convergence of moments for different $\beta$ and $\lambda_{n}$ values. So, the moments obtained from this stochastic resetting model will diverge for the specific parameters extracted from our observed rainfall data. 

In Fig.~\ref{fig7}, we show the temporal evolution of the first two moments calculated analytically from our stochastic resetting model [from Eq.~\eqref{full_PDF} using Eq.~\eqref{eq:moment_def}] and numerically simulating the Langevin equation with random reset and refractory periods as presented in the Sec.~\ref{subsec:moment_convergence}. At saturation, the analytical moments can also be obtained using Eq.~\eqref{eq:moment_incomplete_gamma} as discussed in Sec.~\ref{subsec:stationary_moments}. For both the sub-figures, red dotted line shows the moments obtained from analytical calculation of the model and blue solid line shows the same obtained from simulating the model numerically. For this analysis, we have averaged over $10000$ trajectories obtained by simulating this model with temporal resolution $dt=0.0001$, $\mu=0.5$, $\sigma=0.5$, $x_{0}=1$, $\alpha=0.6$ and $\beta=0.71$. In Fig.~\ref{fig7} (a) and (b), we show the mean and second moment obtained from analytical calculation and simulation respectively. The mean and the second moment obtained from these two calculations converge at saturation.

%\sout{With increasing moment order, we notice that the fluctuation in the simulation solution keeps increasing (from first (mean), second, third to fourth moment shown in Fig.~\ref{fig7} (a), (b), (c) and (d) respectively) and their diverging points also gradually come closer to zero. In Fig.~\ref{fig7} (d), we can see that the analytical solution diverges at around $t=100$, though the result obtained from simulation does not show this feature. Both simulation and observed data are analyzed for a finite sample size and cannot be truly extended up to infinity, and thus, they do not show this diverging feature of the moments.} 

%-----------------------------------------------------------
\subsection{Implications of the empirical waiting time statistics}
\label{subsec:empirical_implications}
%-----------------------------------------------------------

The wet and dry patch distributions extracted from the $700$ stations over the period $2001-2020$ from North-East region of India show that the characteristic exponents vary from station to station and from year to year. Specifically, the wet patch exponent lies in the range $0.34\lesssim\beta\lesssim0.77$, whereas the dry patch exponent lies in the range $0.34\lesssim\alpha\lesssim0.64$.

The representative average values are approximately $\beta\simeq0.51$ and $\alpha\simeq0.40$ respectively. These results indicate that neither the wet nor the dry durations are generally described by a single exponential waiting time distribution. Instead, the observed rainfall records exhibit broad distributions of active and inactive durations.

The empirical values of $\beta$ are particularly significant for the stationary properties of the model. Since they lie below unity, the wet patch survival probability decays more slowly than an ordinary exponential. As a result, the stationary distribution can possess a broad tail, and the existence of its positive moments depends sensitively on the GBM parameters, as established in Sec.~\ref{sec5}. This provides a direct connection between the statistics of rainfall event durations and the amplitude fluctuations observed in the rainfall records.

The dry patch exponent $\alpha$, on the other hand, determines the mean duration of the inactive stage through Eq.~\eqref{eq:mean_dry}. Although it does not directly enter the continuous part of the stationary density, it controls the relative weight of the zero rainfall state. Therefore, the two waiting time distributions play complementary roles: the wet patch statistics govern the temporal persistence of the active dynamics, while the dry patch statistics determine the occupation of the inactive state. Overall, the comparisons between the theoretical predictions and empirical data highlight the importance of incorporating both stochastic resetting and finite refractory periods to capture the intermittent nature of rainfall and its associated statistical features.

%The proposed framework connects the observed distributions of wet and dry durations with the stationary statistics of rainfall intensity, providing a unified description of the active and inactive phases of the rainfall process.

\section{conclusion}
\label{sec:conclusion}

In this work, we have investigated the intermittent nature of rainfall using a stochastic resetting framework incorporating a finite refractory period. The central motivation of our study is that rainfall is not characterized solely by fluctuations in precipitation intensity but also by the temporal organization of active rainfall events and the inactive intervals separating them. An appropriate stochastic description must therefore account for both the evolution of rainfall intensity and the statistical properties of the waiting times between successive events.

We first analyzed observed rainfall records from $700$ stations in North-East India over a twenty year period ($2001-2020$). By decomposing the rainfall time series into alternating wet and dry patches, we characterized the distributions of their durations. Our analysis revealed that both distributions are well described by stretched exponential functions with different characteristic exponents for the active and inactive intervals. These observations establish the statistical basis for incorporating independently distributed resetting and refractory times into the stochastic model.

Motivated by the approximately Log-Normal distribution of nonzero rainfall intensities, we modeled the active rainfall dynamics using geometric Brownian motion. The termination of each active period was represented by a stochastic resetting event, followed by a finite refractory period during which the intensity of the rainfall remains zero. Employing renewal theory, we derived the stationary probability distribution and demonstrated that it consists of a continuous contribution associated with active rainfall and a singular contribution at the reset intensity associated with the inactive state.

We further investigated the stationary moments and established their convergence conditions in terms of the resetting time statistics and the parameters governing the underlying stochastic dynamics. In particular, the stretched exponential exponent plays an important role in determining whether the stationary moments remain finite. This highlights the significance of temporal intermittency in determining the statistical properties of the rainfall intensity distribution.

Finally, comparisons between theoretical predictions and observed rainfall distributions from different stations and years demonstrate the applicability of the proposed framework to the observed rainfall data analyzed. Our results suggest that incorporating the statistics of both wet and dry intervals provides a useful approach to describing intermittent rainfall within a unified stochastic framework. More broadly, the resetting with refractory period approach provides a mathematical framework for studying intermittent stochastic phenomena in which active dynamics is repeatedly interrupted by finite periods of inactivity.

The resetting framework developed in this work provides a multitude of future directions to extend the description of rainfall intermittency. An immediate extension would be to incorporate time dependent or seasonally modulated resetting rates and rainfall parameters to account for nonstationary rainfall dynamics and climatic variations~\cite{Benoit2018}. Furthermore, allowing the resetting process to depend on the instantaneous intensity of rainfall or the preceding wet–dry history could introduce state-dependent and memory-dependent resetting, thus relaxing the assumption of statistically independent successive cycles~\cite{evans2020stochastic,pal2024random}. The finite refractory period considered here could also be generalized to a state-dependent refractory time, potentially capturing the variability in recovery intervals between successive rainfall events. Another interesting direction would be to introduce multiple interacting rainfall stations, with spatially correlated resetting events, to investigate the propagation of rainfall systems and spatio-temporal correlations~\cite{northrop2024stochastic}. Broadly, intermittency is a ubiquitous feature of natural phenomena, arising across a remarkable range of spatial and temporal scales. We hope that the resetting-based framework developed here will provide a unifying perspective for understanding such natural events, opening avenues for exploring the rich interplay between stochastic fluctuations, temporal intermittency, and renewal dynamics across diverse systems.

%%%%%%%%%%%%%%%%%%%%%%%%%%%%%%%%%%%%%%%%%%%%%%%%%%%%%%%%
\section{Acknowledgment}
%%%%%%%%%%%%%%%%%%%%%%%%%%%%%%%%%%%%%%%%%%%%%%%%%%%%%%%%

J. GhoshDastider acknowledges the Ministry of Education (MOE), Government of India, for providing financial support for her research work through the Prime Minister’s Research Fellowship (PMRF) May 2022 scheme. AP acknowledges research funding under the scheme
ANRF/ARGM/2025/001623 from ANRF, India and research support from the Department of Science and Technology, India, SERB Start-up Research Grant Number SRG/2022/000080. AP gratefully acknowledges research support from the Department of Atomic Energy, Government of India via the Apex project ``Modelling Structure \& Dynamics of Soft Matter''.

\section{Data availability statement}
All data supporting the theoretical findings of this study are included in the article and the appendices. The data can be made available upon reasonable request from the authors.

\appendix \label{app} 
\counterwithin{figure}{section}
\section{Derivation of the Time Dependent and Stationary Probability Distributions}
\label{app:probability_distribution}

In the main text in Sec.~\ref{subsec:waiting_times}, the time dependent probability distribution of the rainfall intensity was decomposed into three contributions corresponding to the different temporal configurations of the wet and dry periods. Here, we provide the detailed derivation of its Laplace representation, which facilitates the evaluation of the time dependent and stationary probability distributions. In addition, we provide detailed steps that might be useful for the readers.

\subsection{Time dependent renewal density} \label{K(t) derivation}

In this sub-section we drive the expression of the renewal density $K(t)$ present in Eq.~\eqref{full_PDF}. As the wet as well as dry patch duration distribution ($p_{w}$ and $p_{d}$ respectively) follow stretched exponential distribution, $K(t)$ turns out to be a time dependent quantity for our system. 

To proceed, it is useful to first define the time dependent wet period termination hazard or the effective reset rate 
\begin{equation}
\kappa(t)=\frac{p_w(t)}{S_w(t)},
\end{equation}
where, $p_{w}(t)$ and $S_{w}(t)$ can be found in Eq.~\eqref{eq:wet_pdf} and \eqref{eq:wet_survival} respectively. Here, $\kappa (t)$ represents the instantaneous probability per unit time that a wet period terminates, conditional on its having survived up to time $t$. For an exponentially distributed wet duration, $p_w(t)=r e^{-rt}$, the hazard becomes constant, $\kappa(t)=r$. On the other hand, $K(t)$ represents the renewal density of wet period termination events which means $K(t) dt$ gives the expected number of wet period terminations in the interval $[t,t+dt]$, including the termination of the initial wet period.

The first wet period termination occurs with density $p_w(t)$. For a subsequent wet period termination to occur at time $t$, a previous wet period must have terminated at some time $\tau_{l}$. The system then spends a random dry duration $\tau_{2}$, followed by a new wet period of duration
$t-\tau_{l}-\tau_{2}$. This yields a renewal equation for the density
\begin{equation}
\begin{aligned}
K(t)
={}&p_w(t)+\int_0^t d\tau_{l} K(\tau_{l})\\
&\times \int_0^{t-\tau_{l}}d\tau_{2} 
p_d(\tau_{2})p_w(t-\tau_{l}-\tau_{2}).
\end{aligned}
\end{equation}
Identifying the complete cycle duration density as
\begin{equation}
\phi(t)= \int_0^t d\tau_{2} p_d(\tau_{2})p_w(t-\tau_{2}),
\end{equation}
whose Laplace transform is
given by
\begin{equation}
\widetilde{\phi}(s)
=\widetilde{p}_w(s)\widetilde{p}_d(s),
\end{equation}
we rewrite 
the renewal equation of $K(t)$ as
\begin{equation}
K(t)=p_w(t)+ \int_0^t K(\tau_{l})\phi(t-\tau_{l}) d\tau_{l}.
\label{eq:K_renewal}
\end{equation}

Taking the Laplace transform, we obtain

\begin{equation}
\widetilde K(s)
=\widetilde p_w(s) + \widetilde K(s)\widetilde\phi(s),
\end{equation}

which gives

\begin{equation}
\widetilde K(s)=
\frac{\widetilde p_w(s)}
{1-\widetilde\phi(s)}
=
\frac{\widetilde p_w(s)}
{1-\widetilde p_w(s)\widetilde p_d(s)}.
\label{app:renewal_density}
\end{equation}

This is the renewal density that appears in the probability distribution of rainfall intensity in Eq.~\eqref{eq:P2}, ~ \eqref{eq:P3} and~\eqref{full_PDF}. 

\subsection{Normalization of the transient PDF}

The total probability can be obtained as $\mathcal N(t)=\int_0^\infty P(x,t) dx$ which should be unity in the absence of any sink/source. This is what we intend to show here. 

Using the normalization of $G$ and $\int_0^\infty\delta(x-x_0)\,dx=1$ and computing the integral over $x$ in Eq.~\eqref{full_PDF}, we obtain
\begin{equation}
\begin{aligned}
 \mathcal N(t)&=S_w(t)+\int_0^t d\tau_l\,K(\tau_l)\\
  &\times\int_0^{t-\tau_l}d\tau_2\,p_d(\tau_2)S_w(t-\tau_l-\tau_2)\\
 &+\int_0^t d\tau_l\,K(\tau_l)S_d(t-\tau_l).
\end{aligned}
\end{equation}
Let us define a function $F(t)$ as
\begin{equation}
 F(t)=S_d(t)+\int_0^t p_d(\tau_{2})S_w(t-\tau_{2})d\tau_{2},
\end{equation}
such that
\begin{equation}
 \mathcal N(t)=S_w(t)+\int_0^t K(\tau)F(t-\tau_{l}) d\tau_{l}.
 \label{eq:N}
\end{equation}
As $S_w(0)=S_d(0)=1$, and $S^{'}_{w}(t) dt=-p_{w}(t)$, the differentiation of $F(t)$ with respect to time yields
\begin{equation}
\begin{aligned}
 F^{'}(t)&= -p_d(t)+p_d(t)S_w(0)+\int_0^t p_d(\tau_{2}) S_w'(t-\tau_{2})d\tau_{2}\\
 &=-\int_0^t p_d(\tau_{2})p_w(t-\tau_{2})d\tau_{2}=-\phi(t).
\end{aligned}
\end{equation}

Moreover, $F(0)=1$, so $F(t)=1-\int_0^t\phi(u)du$ is the survival probability of a complete cycle. Differentiating Eq.~\eqref{eq:N}, we obtain
\begin{equation}
\begin{aligned}
\mathcal N'(t)&=-p_w(t)+K(t)F(0)+\int_0^t K(\tau_{l})F'(t-\tau_{l}) d\tau_{l} \\
 &=-p_w(t)+K(t)-\int_0^t K(\tau_{l})\phi(t-\tau_{l}) d\tau_{l} \\
 &=0,
\end{aligned}
\end{equation}
where, the last equality follows directly from Eq.~\eqref{eq:K_renewal}. Since $\mathcal N(0)=1$, conservation of probability follows
\begin{equation}
 \int_0^\infty P(x,t) dx=1,\qquad\text{for all }t\geq0.
\end{equation}

\subsection{Laplace space representation of the probability distribution}\label{app:laplace_transform}

To obtain the stationary probability distribution, we first express Eq.~\eqref{full_PDF} in Laplace space. The Laplace transform of the transient PDF $P(x,t)$ is defined as

\begin{equation}
\widetilde P(x,s)
=\int_0^\infty e^{-st}P(x,t) dt.
\end{equation}
For the ease of calculation, let us define a quantity $Q$ in the Laplace space as
\begin{equation}
Q(x,s|x_0)
=
\int_0^\infty e^{-st}
S_w(t)G(x,t|x_0)dt.
\label{app:Q_definition}
\end{equation}
Similarly, 
$\widetilde p_w(s)$ and $\widetilde p_d(s)$ represent the Laplace transforms of the wet and dry patch duration distributions $p_{w}(t)$ and $p_{d}(t)$ respectively. The Laplace transform of the first term of $P(x,t)$ is
\begin{equation}
\widetilde P_1(x,s|x_0)=Q(x,s|x_0).
\label{app:laplace_P1}
\end{equation}
The second term of $P(x,t)$ involves a convolution of the renewal density, the dry patch probability density, and the propagating contribution associated with a surviving wet period. Its Laplace transform is therefore
\begin{equation}
\widetilde P_2(x,s|x_0)
=
\widetilde K(s)\widetilde p_d(s)Q(x,s|x_0).
\label{app:laplace_P2}
\end{equation}

\begin{comment}
For the third term of $P(x,t)$, we introduce the dry patch survival
probability
\begin{equation}
S_d(t)=\int_t^\infty p_d(u)\,du.
\label{app:dry_survival}
\end{equation}
\end{comment}

% The Laplace transform of the dry patch survival probability $S_{d}(t)$ is given by
% \begin{equation}
% \widetilde S_d(s)
% =
% \frac{1-\widetilde p_d(s)}{s}.
% \label{app:laplace_dry_survival}
% \end{equation}

Similarly, the Laplace transform of the third term of $P(x,t)$ becomes
\begin{equation}
\widetilde P_3(x,s|x_0)
=
\widetilde K(s)
\frac{1-\widetilde p_d(s)}{s}
\delta(x-x_0).
\label{app:laplace_P3}
\end{equation}

Combining Eqs.~(\ref{app:laplace_P1}), (\ref{app:laplace_P2}), and (\ref{app:laplace_P3}), we obtain the complete probability distribution in Laplace space
\begin{equation}
\begin{aligned}
\widetilde P(x,s|x_0)
={}&
\left[1+\widetilde K(s)\widetilde p_d(s)\right]
Q(x,s|x_0)
\\
&+
\widetilde K(s)
\frac{1-\widetilde p_d(s)}{s}
\delta(x-x_0),
\end{aligned}
\label{app:laplace_complete_pdf}
\end{equation}
where recall that
the renewal density is related to the probability densities of the wet and dry periods through the renewal relation in the Laplace space obtained in Eq.~\eqref{app:renewal_density}.

%\begin{equation}
%\widetilde K(s)
%=
%\frac{\widetilde p_w(s)}
%{1-\widetilde p_w(s)\widetilde p_d(s)},
%\label{app:renewal_density}
%\end{equation}

\subsection{Derivation of the stationary probability distribution} \label{app:stationary_pdf}

The stationary probability distribution is obtained by taking the
long time limit of the time dependent distribution. Using the final value theorem, we can write

\begin{equation}
P_{\mathrm{ss}}(x|x_0)
=
\lim_{t\rightarrow\infty}P(x,t|x_0)
=
\lim_{s\rightarrow0}s\widetilde P(x,s|x_0).
\label{app:final_value}
\end{equation}
For finite mean wet and dry patch durations, the small $s$ (i.e. for large $t$) expansions of their Laplace transforms are
\begin{equation}
\widetilde p_w(s)
=
1-s\langle T_w\rangle+O(s^2)
\label{app:wet_expansion}
\end{equation}
and
\begin{equation}
\widetilde p_d(s)
=
1-s\langle T_d\rangle+O(s^2).
\label{app:dry_expansion}
\end{equation}

Substituting these expressions into Eq.~(\ref{app:renewal_density}), we obtain the asymptotic form of the renewal density as
\begin{equation}
\begin{aligned}
\widetilde K(s)
&\simeq
\frac{1-s\langle T_w\rangle}
{1-(1-s\langle T_w\rangle)
(1-s\langle T_d\rangle)}
\\
&\simeq
\frac{1}{s[\langle T_w\rangle+\langle T_d\rangle]}\\
&\simeq
\frac{1}{s\langle T_c\rangle}. \label{app:K_asymptotic}
\end{aligned}
\end{equation}
This implies that 
\begin{align}
    K(t \to \infty)=\lim_{s\rightarrow0} s\widetilde K(s)=\frac{1}{\langle T_c\rangle},
\end{align}
which was essentially used in the main text (Sec. \ref{subsec:renewal_pdf}).
%Introducing the mean duration of a complete wet-dry cycle,
%\begin{equation}
%\langle T_c\rangle
%=
%\langle T_w\rangle+\langle T_d\rangle,
%\label{app:cycle_duration}
%\end{equation}
%\begin{equation}
%\widetilde K(s)
%\simeq
%\frac{1}{s\langle T_c\rangle}.
%\label{app:K_asymptotic}
%\end{equation}
Furthermore, from Eq.~(\ref{app:Q_definition}), we have
\begin{equation}
\lim_{s\rightarrow0}Q(x,s|x_0)
=
\int_0^\infty
S_w(t)G(x,t|x_0)dt.
\label{app:Q_limit}
\end{equation}
Substituting Eqs.~(\ref{app:K_asymptotic}) and (\ref{app:Q_limit}) into Eq.~(\ref{app:laplace_complete_pdf}), and applying the final value theorem, we obtain the stationary distribution as shown in Eq.~\eqref{eq:stationary_full}. 

\begin{comment}
\begin{equation}
\begin{aligned}
P_{\mathrm{ss}}(x|x_0)
={}&
\frac{1}{\langle T_c\rangle}
\int_0^\infty
S_w(t)G(x,t|x_0)\,dt
\\
&+
\frac{\langle T_d\rangle}{\langle T_c\rangle}
\delta(x-x_0).
\end{aligned}
\label{app:stationary_pdf}
\end{equation}
\end{comment}

%Equation~(\ref{eq:stationary_full}) consists of a continuous contribution associated with the stochastic evolution of rainfall intensity during wet periods and a singular contribution at the restart value $x_0$ associated with the dry periods.
%\subsection{Normalization and physical interpretation}

\subsection{Normalization of stationary PDF}
The normalization of the stationary distribution can be verified using
the normalization of the propagator
\begin{equation}
\int_0^\infty G(x,t|x_0)\,dx=1,
\label{app:propagator_normalization}
\end{equation}
and the relation between the wet patch survival probability and the mean wet patch duration
\begin{equation}
\int_0^\infty S_w(t) dt
=
\langle T_w\rangle.
\label{app:wet_survival_mean}
\end{equation}
Integrating Eq.~(\ref{eq:stationary_full}) over the rainfall intensity, we obtain
\begin{equation}
\begin{aligned}
\int_0^\infty P_{\mathrm{ss}}(x|x_0)dx
&=
\frac{1}{\langle T_c\rangle}
\int_0^\infty S_w(t)dt
+
\frac{\langle T_d\rangle}{\langle T_c\rangle}
\\
&=
\frac{\langle T_w\rangle+\langle T_d\rangle}
{\langle T_c\rangle}
=1.
\end{aligned}
\label{app:normalization}
\end{equation}
Thus, the total probability is normalized, with the dynamic and refractory contributions carrying the respective weights.

\begin{comment}
\begin{equation}
f_w=
\frac{\langle T_w\rangle}{\langle T_c\rangle},
\qquad
f_d=
\frac{\langle T_d\rangle}{\langle T_c\rangle},
\label{app:time_fractions}
\end{equation}
where $f_w+f_d=1$.

The stationary distribution therefore reflects the relative fractions of time spent in the wet and dry states. While the mean wet and
dry patch durations determine the relative weights of these two contributions, the detailed form of the wet patch survival probability and the propagator determines the shape of the continuous stationary rainfall intensity distribution.
\end{comment}

\twocolumngrid
\bibliography{references}

\end{document}